\pdfoutput=1
\documentclass[a4paper,fleqn]{cas-dc}
\usepackage[numbers, sort&compress]{natbib}
\usepackage{amsmath,amsfonts}
\usepackage{array}
\usepackage{textcomp}
\usepackage{stfloats}
\usepackage{url}
\usepackage{verbatim}
\usepackage{graphicx}
\usepackage{amssymb}
\usepackage[ruled,linesnumbered]{algorithm2e}
\usepackage{booktabs}
\usepackage{multirow}
\usepackage[shortlabels]{enumitem}
\usepackage{array,multirow,graphicx}
\usepackage{tabularx,ragged2e}
\usepackage{xcolor}
\usepackage[normalem]{ulem}
\usepackage{bbm}
\usepackage{makecell}
\usepackage[flushleft]{threeparttable}
\usepackage{amsmath}
\usepackage{hyperref}
\usepackage{caption}
\usepackage{subcaption}
\usepackage{mathrsfs}
\usepackage{float}
\usepackage{placeins}
\usepackage{flafter}

\newcommand\XPDel[1]{}

\newcommand\YJDel[1]{}

\newcommand\qs[1]{#1}                 

\let\printorcid\relax 

\ExplSyntaxOn
\bool_gset_true:N \g_stm_nologo_bool
\ExplSyntaxOff

\ExplSyntaxOn
\cs_set:Npn \__first_footerline:
{
  \group_begin:
  \small
  \sffamily
  \__short_authors: :~
  { \rmfamily \itshape Robotics ~ and ~ Autonomous ~ Systems ~ 205 ~ (2026) ~ 105632 }
  \group_end:
}
\ExplSyntaxOff

\def\tsc#1{\csdef{#1}{\textsc{\lowercase{#1}}\xspace}}
\tsc{WGM}
\tsc{QE}


\begin{document}
\shorttitle{An End-to-End ``Perception--Decision'' UAV Penetration Strategy Network Based on a Depth Camera}    

\shortauthors{S. Sun et al.}  
\title [mode = title]{An End-to-End ``Perception--Decision'' UAV Penetration Strategy Network Based on a Depth Camera}  

\author[1,2]{Shuwei Sun}
\ead{sswunhuei8102@163.com}


\credit{ Writing - original draft, Methodology, Software}

\nonumnote{\footnotesize\textbf{Accepted manuscript.} This is the author-accepted version of the
article published in \emph{Robotics and Autonomous Systems}, vol.~205, article~105632, November 2026.
The version of record is available at \href{https://doi.org/10.1016/j.robot.2026.105632}{https://doi.org/10.1016/j.robot.2026.105632}.
\copyright~2026 Elsevier B.V. This manuscript version is made available under the CC BY-NC-ND 4.0 licence,
\href{https://creativecommons.org/licenses/by-nc-nd/4.0/}{https://creativecommons.org/licenses/by-nc-nd/4.0/}.}

\author[1,2]{Jingyi Wang}
\ead{2646169750@stu.xjtu.edu.cn}
\credit{Writing – original draft, Visualization, Data curation}

\author[1,2]{Dapeng Yan}\cormark[1]
\ead{dapengyan@xjtu.edu.cn}
\credit{Validation, Resources, Investigation, Funding acquisition}

\author[1,2]{Hui Cao}
\ead{huicao@mail.xjtu.edu.cn}
\credit{Conceptualization, Methodology, Supervision, Project administration, Writing – review and editing}

\affiliation[1]{organization={School of Electrical Engineering, Xi'an Jiaotong University},
            city={Xi'an},
            postcode={710049}, 
            country={China}}

\affiliation[2]{organization={State Key Laboratory of Electrical Insulation and Power Equipment, Xi'an Jiaotong University},
            city={Xi'an},
            postcode={710049}, 
            country={China}}

\cortext[1]{Corresponding author}

\begin{abstract}
With the advancement of Unmanned Aerial Vehicle (UAV) intelligence and the maturation of neural network technology, deep learning-based ``perception-decision'' methods have become a key technological focus. Current research often relies on known environmental information, which neglects or simplifies the perception process of environmental threats and lacks an analysis of dynamic visual threats. This paper proposes an end-to-end ``perception-decision'' UAV penetration strategy network based on a depth camera. By considering the complex dynamic processes of both the UAV and hostile threats, the network integrates a positional time-series information prediction module (PTSPM), a visual feature extraction module (VFEM), and an Adaptive Dual-Vector Fusion Control (ADVFC) module with attention-based feature processing. It then outputs a position guidance direction vector, an avoidance direction vector, and a normalized avoidance urgency coefficient to guide the UAV's flight, effectively enhancing its responsiveness when facing dynamic visual threats. Furthermore, dynamic UAV penetration scenarios and a network training method were designed based on a high-fidelity flight vehicle simulation engine. The experimental results indicate that the proposed penetration strategy network exhibits enhanced responsiveness to dynamic threats and provides a more optimal control strategy. In 16 different penetration scenarios, the UAVs controlled by the penetration strategy network achieved an average penetration success rate of 93\%, demonstrating strong cross-scenario and cross-environment robustness within the studied operating regime.
\end{abstract}




\maketitle

\section{Introduction}

UAV penetration technology is one of the key technologies in modern military and civilian domains. Its core objective is to break through enemy interception and successfully reach a predetermined target by perceiving threats, adjusting attitude, and executing maneuvers\cite{kaifang_learning-based_2021}\cite{Fagundes-Junior._2024}\cite{zhuang_optimization_2024}. This process places extremely high demands on the UAV's capabilities in flight control, autonomous decision-making, situational awareness, and threat assessment\cite{zeng_mec-assisted_2022}. In recent years, benefiting from the rapid development of Artificial Intelligence (AI) and neural networks, UAV penetration technology has been widely applied in fields such as military reconnaissance, precision strikes, and electronic countermeasures\cite{li_multi-uav_2024}\cite{zeng_detection_2024}\cite{moreira_cluster_2021}\cite{luo_uav-cooperative_2022}. 

Although significant progress has been made, effective threat situational awareness and autonomous decision-making control in dynamic, complex, and unknown environments remain major research challenges\cite{tang_review_2024}. In particular, research on end-to-end ``perception-decision'' systems based on visual information is still insufficient.

Currently, research on UAV threat perception and autonomous decision-making is mainly divided into traditional methods and those based on deep learning, each with its own limitations. Traditional methods primarily rely on signal processing techniques (such as radar echoes and acoustic signals) and decision-making systems based on predefined rules\cite{wang_detection_2025}\cite{matsuda_adaptive_2020}, which perform adequately in specific tasks and known environments\cite{zhang_path_2023}. However, in highly complex, dynamic, and unknown environments, the flexibility and adaptability of these methods are severely lacking\cite{wang_detection_2025}\cite{zhang_path_2023}. Their limitations are specifically manifested in: first, the difficulty in rapidly adjusting strategies to cope with emergent situations; second, heavy computational burdens that limit real-time processing capabilities; and third, a general requirement for detailed environmental models or prior knowledge, which restricts their universality and deployment flexibility\cite{zhang_path_2023}\cite{li_uav_2023}.

With the rise of Deep Learning (DL) and Deep Reinforcement Learning (DRL), their powerful data processing and decision-making capabilities have brought new breakthroughs to UAV autonomy\cite{alahmed_enhancing_2024}\cite{koubaa_drone_2021}. DRL integrates the perceptual abilities of deep learning with the decision-making capabilities of reinforcement learning, effectively solving decision-making problems in high-dimensional state spaces. It has achieved significant results in fields like UAV navigation and obstacle avoidance\cite{Fagundes-Junior._2024}\cite{alahmed_enhancing_2024}\cite{liu_ppo-based_2023}\cite{cui_intelligent_2023}. However, even advanced DRL methods face challenges. Particularly in highly dynamic environments, the massive volume of interaction data and rapidly moving obstacles make it difficult for most DRL methods to converge, leading to low training efficiency\cite{Fagundes-Junior._2024}\cite{wang_autonomous_2019}.

In terms of threat perception, existing research often relies on known environmental information, simplifying or even neglecting the process of perceiving dynamic visual threats. For example, during aerial combat, a UAV must perceive and evade dynamic obstacles or enemy threats in real-time, which places extremely high demands on its visual perception and rapid decision-making abilities\cite{kaifang_learning-based_2021}\cite{Fagundes-Junior._2024}. Concurrently, current research exhibits a disconnect between visual information processing and decision control, making it difficult to form an efficient, end-to-end ``perception-decision'' closed loop\cite{cui_intelligent_2023}\cite{ding_monocular_2022}. To address these challenges, this paper aims to propose an end-to-end ``perception-decision'' policy network for UAV penetration based on a depth camera. The core innovations of this paper are as follows:

\begin{itemize}
    \item Fusion of multi-modal information and attention mechanisms: By integrating positional-temporal information, visual features, and attention mechanisms, the network achieves comprehensive and precise perception of both its own and the enemy's dynamic changes.
    \item Output of precise flight decision commands: The network directly outputs multi-dimensional commands, including position guidance, evasion direction, and normalized avoidance urgency coefficient, to guide the UAV in performing precise evasive maneuvers, thereby enhancing its rapid response capabilities against dynamic visual threats.
    \item Design of a simulation-based training method: A dynamic penetration scenario is constructed using a high-fidelity flight simulation engine, and a specialized network training method is designed to validate the algorithm's performance and effectively reduce the ``sim-to-real'' gap.
\end{itemize}

The remainder of this paper is organized as follows: Section 2 introduces related work; Section 3 constructs the UAV visual penetration scenario and describes the flight control system; Section 4 elaborates on the proposed network model, including its core modules and information processing flow; Section 5 presents the network training method based on the Artificial Potential Field method; Section 6 showcases experimental results in the high-fidelity simulation environment; finally, Section 7 concludes the paper and discusses future work.

\section{Related Work}

Research on autonomous UAV penetration can be divided into two broad categories: \emph{model-based} decision methods and \emph{learning-based} approaches. Model-based methods rely on explicit physical or geometric models and optimization, while learning-based methods use data to infer perception and control policies suitable for complex, uncertain environments.

\subsection{Model-based Penetration and Control}
Model-based approaches formulate penetration as path planning or optimal-control problems. Path-planning algorithms seek collision-free trajectories under threat constraints and include variants such as improved particle swarm optimization (IHPSO) \cite{luo_uav_2023}, A*-based fast planners \cite{zhang_novel_2020}, Ant Colony Optimization, Genetic Algorithms, Grey Wolf Optimizer and sampling-based planners (e.g. Informed-RRT*) \cite{chen_coverage_2022,chen_adaptive_2021,ahmad_path_2024,wu_dynamic_2024}. Optimal-control formulations (including differential-game and receding-horizon methods) directly synthesize control commands for trajectory tracking or threat-avoidance \cite{kahouadji_real-time_2020,chen_adaptive_2016,zhang_event-triggered_2021,fu_trajectory_2022,yang_autonomous_2024}.

These methods are well understood and can provide performance guarantees when models are accurate. Their principal limitations are (i) dependence on accurate environment/agent models or simplifying assumptions that break down under highly dynamic or adversarial conditions, (ii) computational burden and reduced real-time responsiveness when environmental information is incomplete or rapidly changing \cite{zhang_path_2023}, and (iii) typical separation of perception, planning and control, which hinders end-to-end deployment from raw sensor input to low-level commands.

\subsection{Learning-based Decision and Perception}
Learning-based methods mitigate some modeling assumptions by learning policies or perception models from data. Deep reinforcement learning (DRL) has been applied to UAV navigation and cooperative penetration (e.g. DDPG variants for single- and multi-UAV tasks) and layered RL schemes for improved global performance \cite{luo_uav-cooperative_2022,ali_path_2024,cui_uav_2021}. DRL avoids hand-crafted objective design but can suffer from large sample complexity and unstable convergence, particularly in high-dimensional, rapidly changing, or adversarial environments \cite{Fagundes-Junior._2024,wang_autonomous_2019}.

Separately, deep perception methods (CNNs, Transformers) have advanced target detection, tracking and state estimation from camera/LiDAR data \cite{zeng_detection_2024,li_6dof-3d:_2024,bhagat_uav_2020}. However, most existing pipelines decouple perception and control: a perception module estimates state variables which are then processed by a planner/controller. This modular design increases latency and often prevents the learned perception features from being directly optimized for control objectives \cite{cui_intelligent_2023,ding_monocular_2022}.

\qs{Related work also includes end-to-end visuomotor policy learning, which maps visual observations and motion context directly to control-oriented outputs, multimodal fusion of image, geometric, and temporal cues, and expert-guided learning with privileged information available only during training.}

\subsection{Summary of Gaps}
In sum, model-based methods offer interpretability and guarantees but lack robustness to unmodeled dynamics and tightly coupled visual threats. Learning-based methods provide flexibility but face (i) scalability and sample-efficiency challenges in adversarial, fast-changing tasks, and (ii) a prevalent lack of true end-to-end \emph{perception-to-decision} architectures that map raw sensor inputs directly to control commands with the temporal precision required for agile penetration maneuvers.

\qs{Existing studies therefore remain divided among RL-based navigation, modular perception-control pipelines, and multimodal fusion frameworks that do not target penetration-oriented end-to-end decision output under privileged expert supervision. A gap remains for a sensor-level \emph{perception-to-decision} architecture that maps depth observations and kinematic context directly to agile penetration commands.}

\qs{The novelty of this work is not a new GRU, YOLO, or attention primitive, but a task-specific \emph{perception-to-decision} formulation for dynamic UAV penetration under partial observation. Depth observations and kinematic context are processed jointly; expert action is decomposed into target guidance, avoidance direction, and avoidance urgency; and these components are fused in velocity-command space for fast arbitration against multiple dynamic interceptors. This differs from monolithic reward-driven DRL policies and from modular pipelines that pass perception outputs to a separate planner or controller.}

Motivated by these gaps, this work develops an end-to-end \emph{perception–decision} policy network that directly maps depth-camera observations to multi-dimensional control outputs (positional guidance, evasion direction and urgency). The proposed architecture fuses multi-modal information with attention mechanisms and is trained to produce control commands optimized for dynamic visual adversarial scenarios, thus bridging perception and control while improving real-time responsiveness and robustness.

\section{Scenario Analysis and Penetration Flight Control Process}\label{Scenario Analysis and Penetration Flight Control Process}

\subsection{Penetration scenario analysis}\label{Penetration scenario analysis}

For the penetration scenario, we focus on studying the process in which a UAV confronts multiple dynamic interceptors, assesses threats through visual perception, makes necessary flight control responses, successfully penetrates, and ultimately reaches the designated target. The research on this problem is primarily constrained by the following four factors:
\begin{enumerate}
    \item The number of UAVs and interceptors affects the effectiveness of the penetration decision-making.            
    \item The spatial distribution of interceptors during the penetration process influences the effectiveness of the decision-making.
    \item The interception methods of interceptors during the penetration process impact the effectiveness of the decision-making.
    \item The visual perception capabilities and flight control methods of the UAV during the penetration process affect the response speed and extent of the decision-making, as well as the generalization ability of the algorithm across different aircraft models.
\end{enumerate}
To address these four issues, we propose three hypotheses to limit the scope of the penetration decision-making research:

\textbf{Hypothesis 1}: Both the UAV and interceptors belong to the same type of UAVs, with the number of UAVs denoted as $N_{uav}=1$, and the number of interceptors as $N_{interceptor}=3$. The problem is described as a one-vs-many dynamic UAV penetration process, where the penetration response is made by the UAV itself based on its visual perception during flight.

\begin{figure*}[h!]
    \centering
    \includegraphics[width=0.55\linewidth]{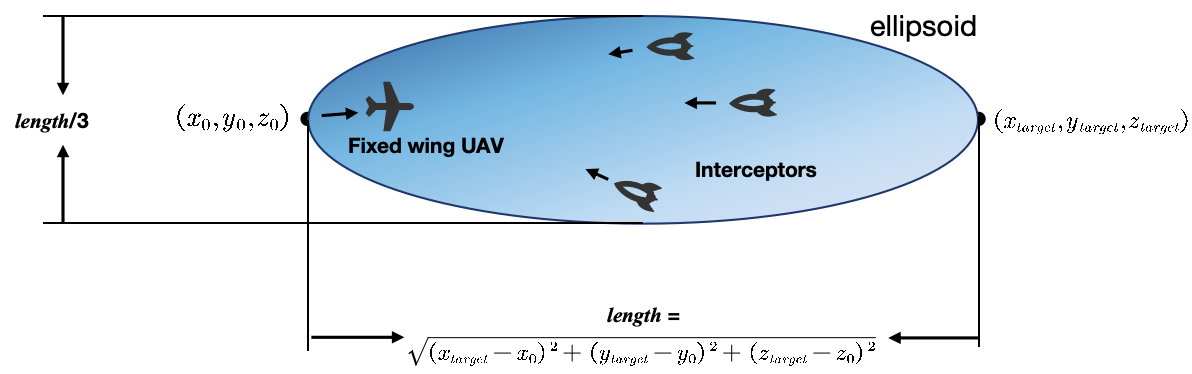}
    \caption{Modeling and analysis of typical scenarios of penetration game for high speed UAV}
    \label{Modeling and analysis of typical scenarios of penetration game for high speed UAV}
\end{figure*}

\textbf{Hypothesis 2}: The UAV needs to execute a target point flight mission during the penetration process. Let the starting point of the UAV flight be $\left( x_0,y_0,z_0 \right)$ and the target point be $\left( x_{target},y_{target},z_{target} \right)$, where $x_0<x_{target}$ and $y_0<y_{target}$. The spatial position of the interceptors is denoted as $\left( x_{inter,i}\left( t \right) ,y_{inter,i}\left( t \right) ,z_{inter,i}\left( t \right) \right) $, where $t$ represents the mission execution time. At time $t=0$, the initial moment, the interceptors are distributed between the starting point and the end point, as shown in Fig.~\ref{Modeling and analysis of typical scenarios of penetration game for high speed UAV}.

At the initial moment, the interceptors are located within an ellipsoid with the long axis extending from the UAV's starting point to its endpoint, and the short axes both being one-third the length of the long axis. The UAV departs from the starting point, breaks through the interception by the interceptors, and successfully reaches the endpoint, which is considered a successful penetration.

\textbf{Hypothesis 3}: Both the UAV and the interceptors have the same basic flight dynamics control methods, and both are modeled as axially symmetric 6-degree-of-freedom rigid body motion models.

\subsection{Flight control system design}\label{Flight control system design}

The interaction process in a UAV penetration scenario primarily involves five components: UAV, interceptors, the environment, sensors, and flight control systems. The relationship of the scenario interaction process is illustrated in Fig.~\ref{Interaction among aircraft, environment, sensors and flight control system}.

\begin{figure*}[htbp!]
    \centering
    \includegraphics[width=0.55\linewidth]{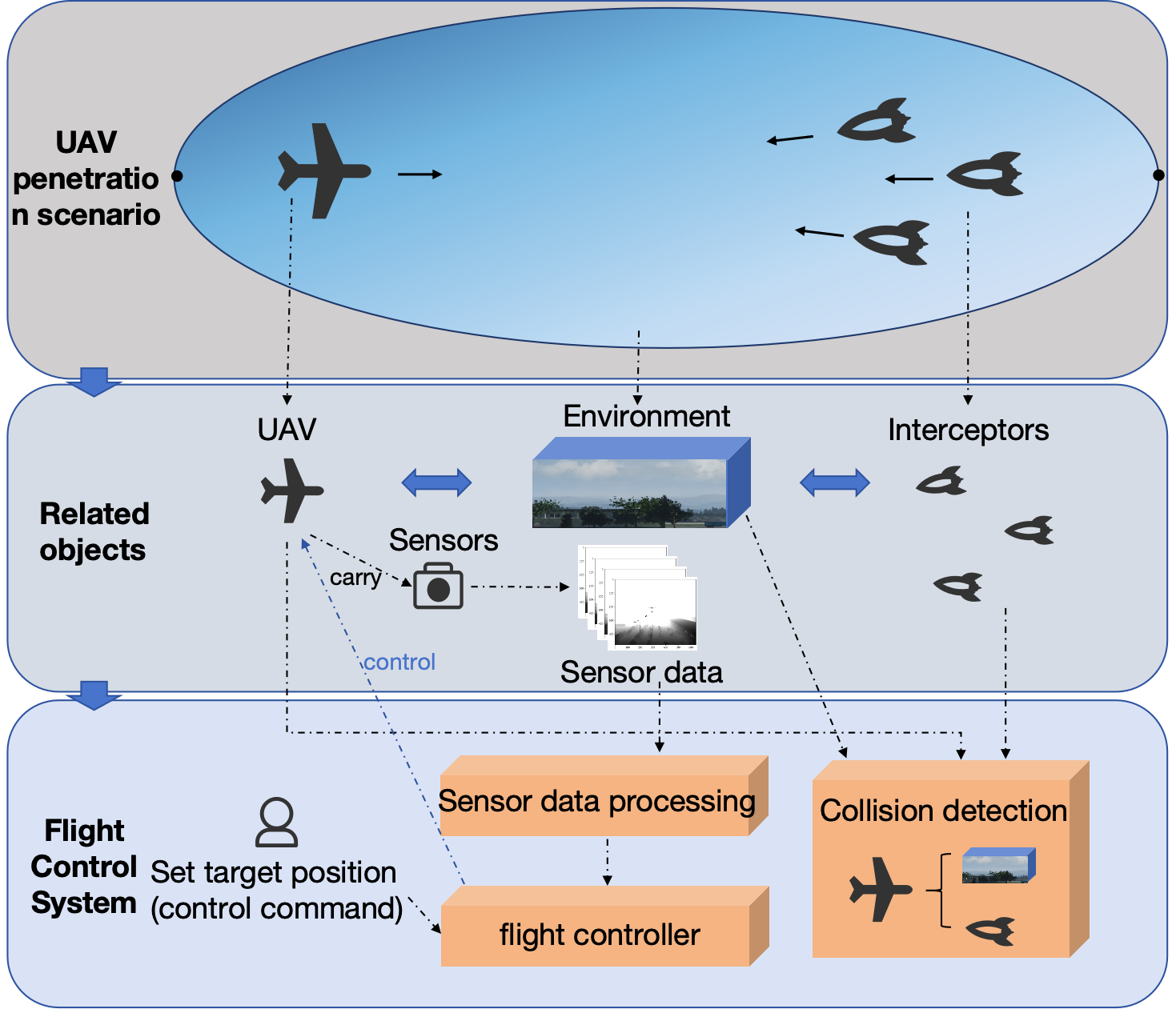}
    \caption{Interaction among UAV, Interceptors, environment, sensors and flight control system}
    \label{Interaction among aircraft, environment, sensors and flight control system}
\end{figure*}

In the figure, the aerodynamic processes among UAVs, interceptors, and the environment are simulated by the simulation engine, and will not be elaborated on here. Our focus is on the research and design of the flight control system, which comprises three modules: collision detection, sensor data processing, and the flight controller. Among these, sensor data processing primarily converts raw visual sensor information into a standardized format for deep network input.

\subsubsection{Collision detection module}\label{Collision detection module}

The collision detection module is used during the penetration process to determine whether the interceptor has successfully intercepted the UAV. The collision detection module requires the input of position information for each flight vehicle. At time $t$, let the spatial position of the UAV be $\left( x_{UAV}\left( t \right) ,y_{UAV}\left( t \right) ,z_{UAV}\left( t \right) \right) $ and the spatial position of the interceptor be $\left( x_{inter,i}\left( t \right) ,y_{inter,i}\left( t \right) ,z_{inter,i}\left( t \right) \right) $, $i\in \left[ 1,N_{interceptor} \right] $, with the assumed safety distance denoted as $r_{safe}$. Whether a collision occurs for the UAV is expressed as shown in Eq.~\eqref{equation1}.

\begin{equation}
    \begin{aligned}
        \xi _{UAV-intc}\left( t \right) = 
        \begin{cases} 
            0, & \text{For any } i, \\ 
            & r_{UAV-intc}\left( i,\ t \right) > r_{safe}, \\
            1, & \text{Exist } i, \\ 
            & r_{UAV-intc}\left( i,\ t \right) \leq r_{safe}.
        \end{cases}
    \end{aligned}
    \label{equation1}
\end{equation}

In this equation, $\xi _{UAV-intc}\left( t \right) $ represents a logical variable indicating whether the UAV collides with the interceptor; $\xi _{UAV-intc}\left( t \right) = 0 $ indicates no collision at time $t$, while $\xi _{UAV-intc}\left( t \right) = 1 $ indicates a collision has occurred. Here, $r_{UAV-intc}\left( i,\ t \right) $ represents the distance between the UAV and the $i$-th interceptor at time $t$.

\subsubsection{Flight controller}\label{Flight controller}

\begin{figure*}[htbp]
    \centering
    \includegraphics[width=0.55\linewidth]{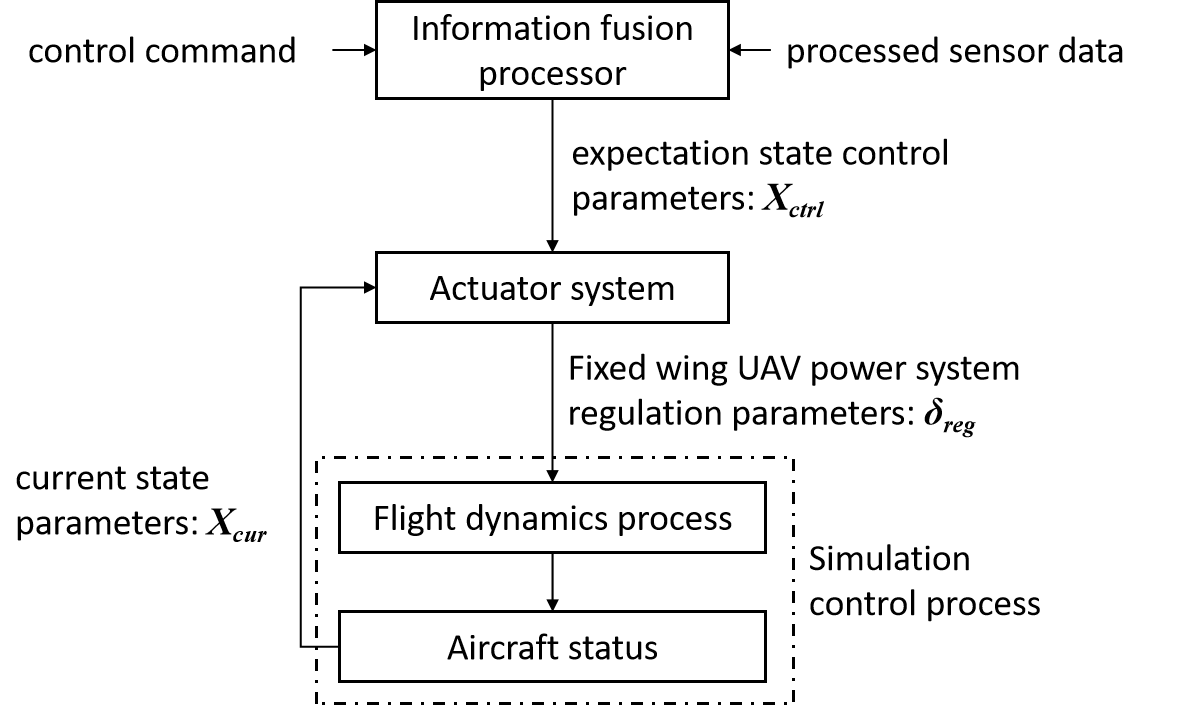}
    \caption{Flight controller control process}
    \label{Flight controller control process}
\end{figure*}

The flight controller needs to receive the operator's control commands (Target point) in real time, along with the processed sensor data, and output flight control parameters in real time. The related process is illustrated in Fig.~\ref{Flight controller control process}.

The flight controller mainly includes an information fusion processor, an actuator system, flight dynamics processes, and the aircraft state. The information fusion processor receives control commands and sensor data, outputting the desired translational velocity command $X_{ctrl}$; the actuator system receives $X_{ctrl}$ and the current state parameters $X_{cur}$, converting them into power system regulation parameters $\delta _{reg}$ through inner and outer loop PID control. The aircraft performs corresponding adjustments, affecting the flight dynamics process and ultimately influencing the aircraft state, where the flight dynamics process and aircraft state are realized through a simulation engine controlling the interaction between the aircraft and the environment. 

For the information fusion processor, we use our policy network. This network transforms relevant information into the desired translational velocity command $X_{ctrl}$, guiding the UAV to perform penetration and ultimately reach the target position. The implementation details will be elaborated in Section \ref{Visual information perception and fusion processings} of this paper. For the actuator system, by receiving $X_{ctrl}$ and $X_{cur}$, it converts them into the regulation parameter $\delta _{reg}$ of the UAV's power system. 

The state of UAV can typically be described by position (three-dimensional coordinates $x, y, z$), attitude (roll angle $\gamma $, pitch angle $\theta $, yaw angle $\psi $), and velocity (linear velocities $v_x, v_y, v_z$ and angular velocities $\omega _{\gamma},\omega _{\theta},\omega _{\psi}$). \qs{Here the policy serves as a penetration-oriented mid-level guidance layer rather than a full actuator-level controller. Predicting 6-DOF control variables from partial visual observations would enlarge the action space and entangle threat-response reasoning with stabilization and allocation. We therefore output only a desired translational velocity command, while the simulator's 6-DOF dynamics and PID loops enforce feasible tracking and attitude stabilization.} Thus, $X_{ctrl}$ can be expressed in the following Eq.~\eqref{equation3}.

\begin{equation}
    \begin{aligned}
        X_{ctrl}\left( t \right) =\left[ v_{ctrl,x}\left( t \right) ,v_{ctrl,y}\left( t \right) ,v_{ctrl,z}\left( t \right) \right] 
    \end{aligned}
    \label{equation3}
\end{equation}

In this equation, $\left[ v_{ctrl,x}\left( t \right) ,v_{ctrl,y}\left( t \right) ,v_{ctrl,z}\left( t \right) \right] $ is the desired translational velocity command of the UAV at time $t$. Similarly, $X_{cur}$ can be expressed in the following Eq.~\eqref{equation4}.

\begin{equation}
    \begin{aligned}
        X_{cur}\left( t \right) =\left[ v_{cur,x}\left( t \right) ,v_{cur,y}\left( t \right) ,v_{cur,z}\left( t \right) \right] 
    \end{aligned}
    \label{equation4}
\end{equation}

The power system regulation parameters $\delta _{reg}$ mainly include elevator deflection angle $\delta _e$, aileron deflection angle $\delta _a$, rudder deflection angle $\delta _r$, and propeller thrust $T$. For a specific control unit in the power system of a UAV, it can be simplified as a first-order (or second-order) inertial element superimposed with a linear steady-state function \cite{coates_propulsion_2019}\cite{marzouk_coupled_2024}. The six-degrees-of-freedom (6-DOF) dynamic model of the UAV is composed of four parts: dynamics, kinematics, geometric relationships, and mass variation \cite{zhuang_optimization_2024}. As this model is simulated by a simulation engine, it will not be elaborated upon further here.

\section{End-to-End ``Perception-Decision'' UAV Penetration Strategy Network}\label{Visual information perception and fusion processings}

\begin{figure*}[htbp]
    \centering
    \includegraphics[width=0.95\textwidth]{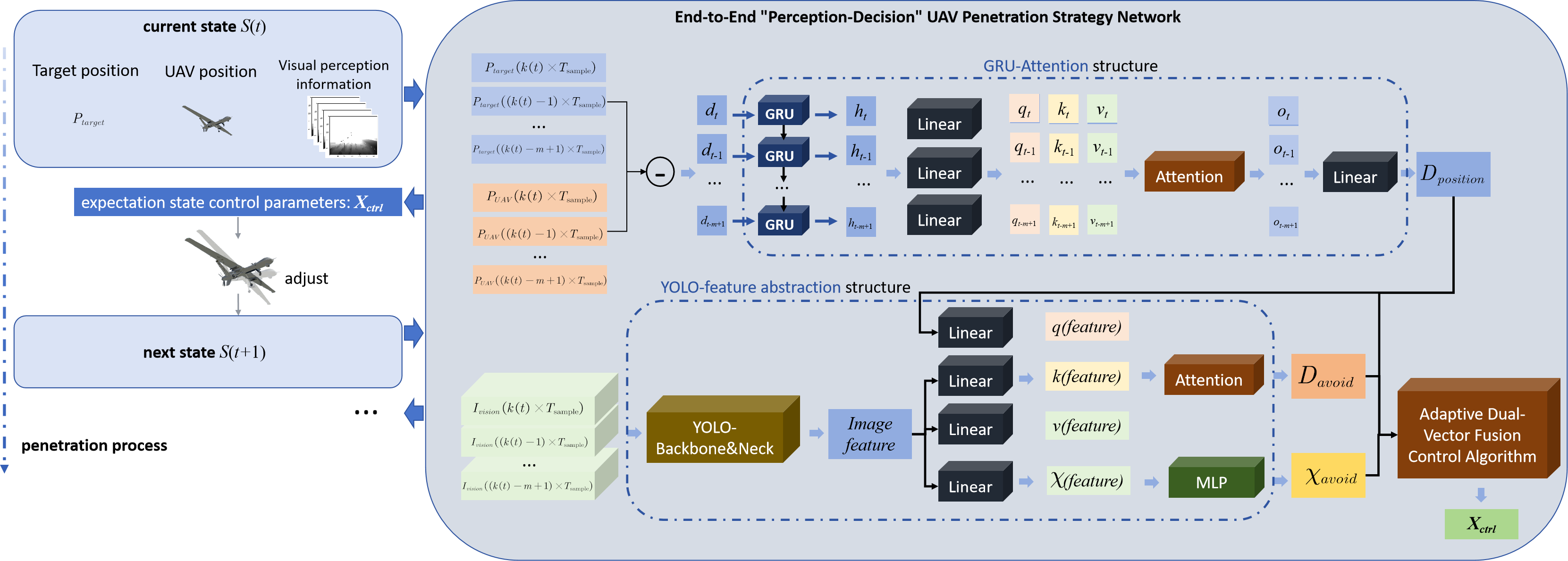}
    \caption{End-to-End ``Perception-Decision'' UAV Penetration Strategy Network. The network consists of two parallel branches: a GRU-Attention structure (PTSPM) for target tracking and a YOLO-feature abstraction structure (VFEM) for dynamic threat perception. Their outputs are fused by an adaptive algorithm into a final control command.}
    \label{UAV visual information fusion processing flow}
\end{figure*}

To achieve an effective end-to-end ``perception-decision'' capability for UAV penetration, the strategy network proposed in this paper is designed to directly map real-time sensor inputs to flight control commands. As illustrated in Fig. \ref{UAV visual information fusion processing flow}, the core design of the network lies in processing the complex dynamic information of both the UAV and environmental threats. It comprises two core parallel branches: a Positional Time-Series Prediction Module (PTSPM) and a Visual Feature Extraction Module (VFEM), which work in concert to generate a comprehensive flight strategy.

\qs{The overall workflow begins with the acquisition of the sensor-level state $S_t$, containing the target position $P_{\text{target}}$, the UAV's own position $P_{\text{UAV}}(t)$, and visual information $I_{\text{vision}}(t)$. The network then processes this temporal data to output three key decision parameters: a position guidance direction vector ($D_{position}$), an avoidance direction vector ($D_{avoid}$), and a normalized avoidance urgency coefficient ($\chi_{avoid}\in[0,1]$). Finally, these parameters are fused by an Adaptive Dual-Vector Fusion Control Algorithm to generate the desired velocity command $X_{ctrl}$.}

\qs{We adopt depth-camera observations rather than RGB-only input or RGB/LiDAR fusion because this task depends mainly on geometric proximity and collision-relevant spatial structure. Depth provides range cues more directly than RGB and is less sensitive to texture and illumination, while the single-sensor setup isolates the contribution of the perception-decision architecture itself. Depth is therefore the most suitable compromise for the present task and simulator interface, rather than a universally superior sensing modality.}

\subsection{Positional Time-Series Prediction Module (PTSPM)}\label{Positional Time-Series Prediction Module}

The core task of the PTSPM is to generate the position guidance direction vector, $D_{position}$. The input to this module is a time series of relative displacement vectors, $d_t = P_{\text{target}} - P_{\text{UAV}}(t)$. To process this sequence, we designed a GRU-Attention structure.
\qs{GRU is used in PTSPM as a compromise between temporal modeling and real-time efficiency. The input is a short sequence of relative target--UAV displacements, so the main requirement is low-latency modeling of short-to-medium dependencies. Relative to LSTM, GRU has fewer gates and parameters; relative to Transformer-style encoders, it offers a stronger sequential inductive bias and better data efficiency for compact state sequences. LSTM baselines are retained to verify that this lighter design does not sacrifice decision quality.}

First, the input sequence $[d_t, d_{t-1}, \dots, d_{t-m+1}]$ is fed into a Gated Recurrent Unit (GRU) network. The GRU uses an update gate $z_t$ and a reset gate $r_t$ to control the flow of information, generating a hidden state $h_t$ at each time step:
\begin{align}
    z_t &= \sigma(W_z \cdot [h_{t-1}, d_t]) \\
    r_t &= \sigma(W_r \cdot [h_{t-1}, d_t]) \\
    \tilde{h}_t &= \tanh(W_h \cdot [r_t \odot h_{t-1}, d_t]) \\
    h_t &= (1 - z_t) \odot h_{t-1} + z_t \odot \tilde{h}_t
\end{align}
This mechanism allows the network to effectively capture short-to-medium temporal dependencies in the UAV's trajectory. The resulting sequence of hidden states, $H = [h_t, h_{t-1}, \dots, h_{t-m+1}]$, is then passed through linear layers to generate Query ($Q$), Key ($K$), and Value ($V$) matrices.

An Attention Mechanism (AM) then computes a weighted sum of the values, allowing the model to focus on the most relevant time steps. The output context vectors $o_t$ are calculated using scaled dot-product attention:
\begin{equation}
    \text{Attention}(Q, K, V) = \text{softmax}\left(\frac{QK^T}{\sqrt{d_k}}\right)V
\end{equation}
where $d_k$ is the dimension of the key vectors. Finally, these context vectors are passed through a linear layer to produce the final position guidance direction vector, $D_{position}$.

\subsection{Visual Feature Extraction Module (VFEM)}\label{Visual Feature Extraction Module}

The VFEM is designed to handle dynamic visual threats by processing a sequence of depth images,

\noindent $[I_{\text{vision}}(t), \dots, I_{\text{vision}}(t-m+1)]$. Its architecture is labeled as the YOLO-feature abstraction structure.

A YOLO-based Backbone\&Neck acts as a powerful real-time feature extractor, processing the image sequence to produce a high-dimensional feature map, which we denote as $F_{\text{img}}$. This feature map encapsulates critical spatial and temporal information about potential threats. $F_{\text{img}}$ is then fed into two parallel paths:

\qs{The YOLO-style Backbone\&Neck is used because interception requires real-time extraction of threat-relevant depth cues across multiple apparent scales. A threat may appear as a small distant contour and quickly expand into a dominant local structure. Compared with generic classification backbones, the backbone-neck design better preserves the multi-scale localization cues needed to infer both avoidance direction and urgency under low-latency constraints.}

1.  Avoidance Direction Path: To determine the optimal escape route, $F_{\text{img}}$ is transformed into Query ($q_{\text{feat}}$), Key ($k_{\text{feat}}$), and Value ($v_{\text{feat}}$) vectors via separate linear layers. An attention mechanism then computes the avoidance direction vector $D_{avoid}$ by focusing on the most threatening features in the visual input.

2.  \qs{Avoidance Urgency Path: Simultaneously, $F_{\text{img}}$ is passed through another linear layer to produce a feature representation $\chi_{\text{feat}}$. This representation is then processed by a Multi-Layer Perceptron (MLP) to regress the normalized avoidance urgency coefficient, $\chi_{avoid}\in[0,1]$.}
    \begin{equation}
        \chi_{avoid} = \text{MLP}(\text{Linear}(F_{\text{img}}))
    \end{equation}
This dual-output design provides a nuanced response: not only where to move ($D_{avoid}$) but also how urgently to perform the maneuver ($\chi_{avoid}$), directly enhancing the UAV's responsiveness.

\subsection{Adaptive Dual-Vector Fusion Control}\label{Adaptive Dual-Vector Fusion Control}

\begin{figure*}[htbp]
    \centering
    \includegraphics[width=0.6\textwidth]{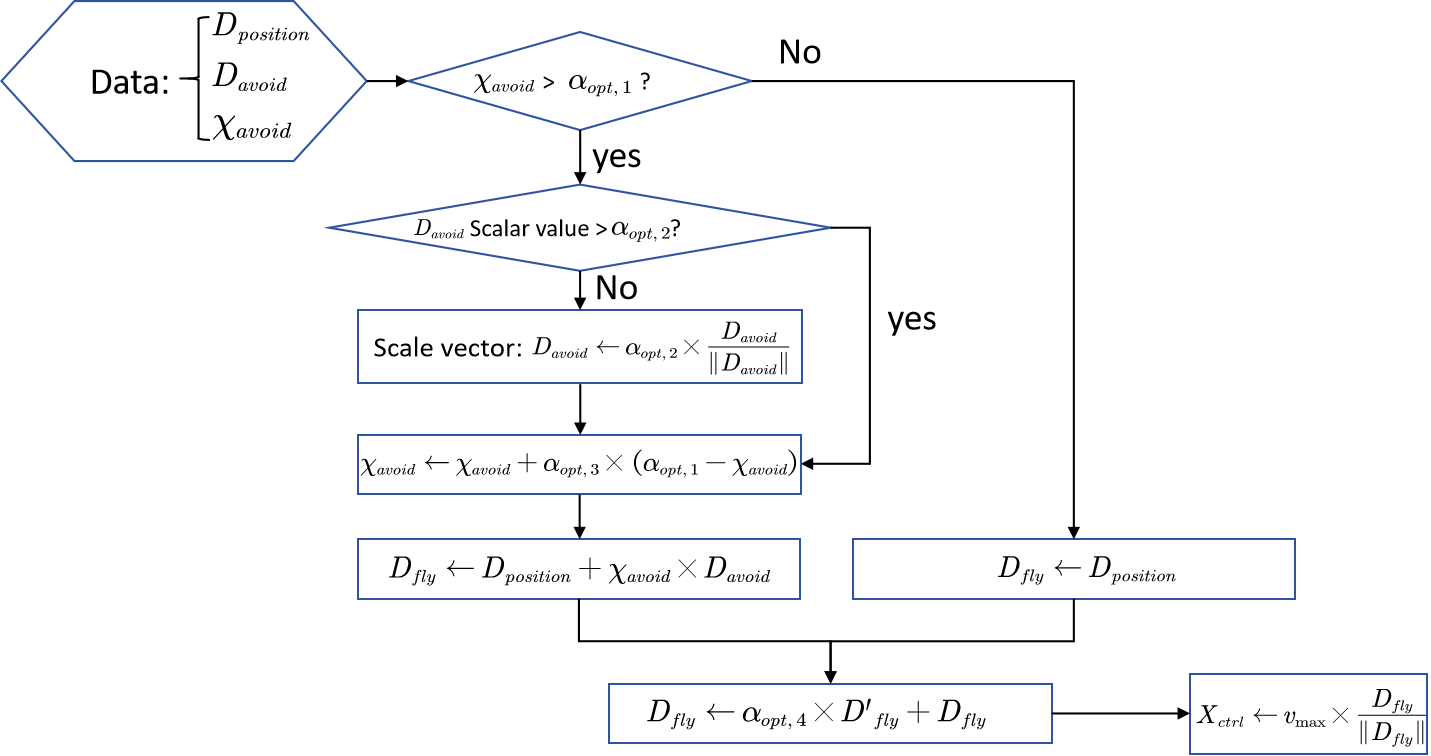}
    \caption{Comprehensive optimization process flow chart}
    \label{Comprehensive optimization process flow chart}
\end{figure*}

The final stage intelligently combines the guidance command from the PTSPM with the avoidance command from the VFEM. As shown in Fig. \ref{Comprehensive optimization process flow chart}, the Adaptive Dual-Vector Fusion Control Algorithm (ADVFC) uses the normalized avoidance urgency coefficient $\chi_{avoid}$ together with a small set of manually specified control-refinement coefficients $\alpha_{\mathrm{opt}}=[\alpha_0,\alpha_1,\alpha_2,\alpha_3]$. \qs{These coefficients are fixed rather than learned and suppress overly stiff or oscillatory maneuvers through minimum avoidance magnitude, urgency damping, and first-order directional inertia.}

\qs{Let $\chi_t=\chi_{avoid}(t)$, $\hat{D}_{position,t}=D_{position}(t)/\|D_{position}(t)\|_2$, and $D_{avoid,t}=D_{avoid}(t)$. The avoidance branch is adjusted as}
\begin{equation}
    \tilde{D}_{avoid,t} =
    \begin{cases}
        D_{avoid,t}, & \chi_t \leq \alpha_0 \text{ or } \|D_{avoid,t}\|_2 \geq \alpha_1,\\
        \alpha_1 \dfrac{D_{avoid,t}}{\|D_{avoid,t}\|_2}, & \chi_t > \alpha_0 \text{ and } \|D_{avoid,t}\|_2 < \alpha_1,
    \end{cases}
\end{equation}
\qs{The urgency coefficient is then damped as}
\begin{equation}
    \tilde{\chi}_t =
    \begin{cases}
        \chi_t, & \chi_t \leq \alpha_0,\\
        (1-\alpha_2)\chi_t + \alpha_2 \alpha_0, & \chi_t > \alpha_0.
    \end{cases}
\end{equation}
\qs{The fused direction is}
\begin{equation}
    \bar{D}_t = \hat{D}_{position,t} + \tilde{\chi}_t \tilde{D}_{avoid,t},
\end{equation}
\qs{and the final command is smoothed as}
\begin{equation}
    D_{\text{fly},t} =
    \begin{cases}
        \bar{D}_t, & t=1,\\
        \alpha_3 D_{\text{fly},t-1} + \bar{D}_t, & t>1.
    \end{cases}
\end{equation}
\qs{Here, $\alpha_0$ is the threat-activation threshold, $\alpha_1$ the minimum avoidance magnitude, $\alpha_2$ the urgency-damping coefficient, and $\alpha_3$ the smoothing term. The fusion law is therefore deterministic and reproducible rather than a separately learned weighting module.} This adaptive fusion process synthesizes the outputs into a single, coherent control command, $X_{ctrl}$, which combines the final direction $D_{\text{fly}}$ with a speed command to enable precise motion execution.

\section{Training Methodology: Imitation Learning from a Privileged Expert}\label{sec:training_method}

\begin{figure*}[htbp]
    \centering
    \includegraphics[width=0.55\textwidth]{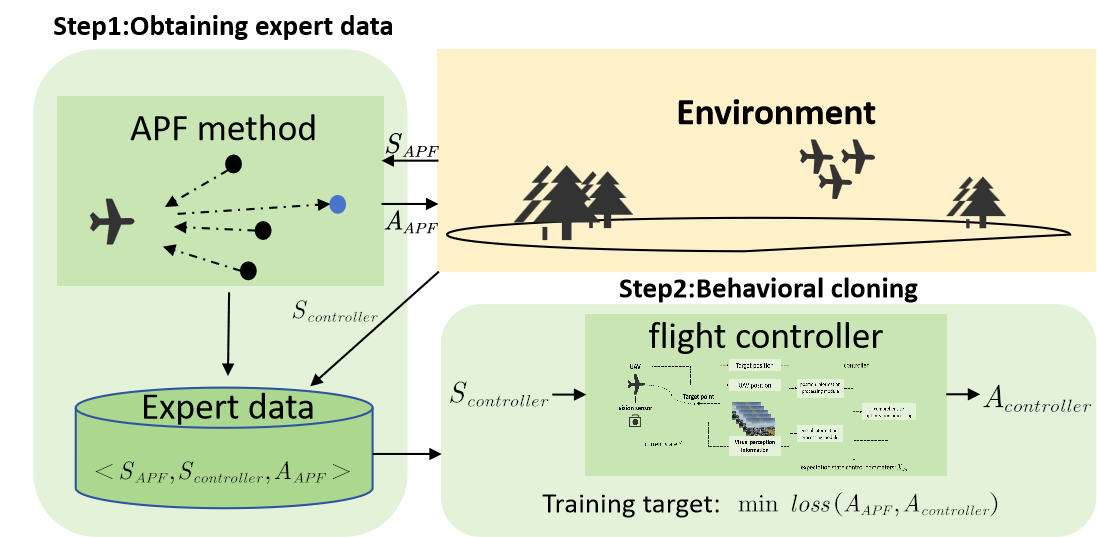}
    \caption{The APF-BC training process. An expert agent using the APF method generates optimal state-action pairs in a high-fidelity simulator. This expert dataset is then used to train the penetration strategy network via supervised Behavior Cloning.}
    \label{fig:apf_bc_process}
\end{figure*}

A primary challenge in developing our network is sourcing a large-scale, high-quality dataset of optimal control actions for training. To address this, we designed a robust training methodology, as outlined in the abstract, based on a \textbf{high-fidelity flight vehicle simulation engine}. This approach leverages imitation learning, specifically Behavior Cloning (BC), to train our network to mimic the behavior of a ``privileged expert'' policy generated by the Artificial Potential Field (APF) method. This APF-BC framework is depicted in Fig~\ref{fig:apf_bc_process}.

The core idea is to decouple the problem: first, we generate optimal control trajectories using a classical method (APF) that has access to perfect, ground-truth state information within the simulator—an advantage a real-world UAV would not possess. Second, we train our neural network to replicate these expert actions using only the noisy, partial observations available from its on-board sensors (i.e., time-series position and depth images). This process effectively teaches the network to map complex sensory inputs directly to expert-level decisions, enabling it to handle the \textit{dynamic visual threats} mentioned in the abstract.
\qs{The network receives only partial visual and kinematic observations, not the privileged interceptor states used by the APF expert. APF-BC therefore trains the policy to associate depth and motion cues with target guidance, avoidance direction, and avoidance urgency under partial observation, rather than to read full threat states directly.}

\subsection{Privileged Expert Data Generation via APF}\label{Privileged Expert Data Generation via APF}

The APF method serves as our privileged expert, navigating the simulated environment by treating the UAV as a point mass in a force field. The target exerts an attractive force, while dynamic threats (interceptors) exert repulsive forces.

The attractive force vector $\boldsymbol{F}_{\text{target}}$, which guides the UAV toward its goal, is defined as a unit vector pointing from the UAV's current position $\boldsymbol{p}_{\text{current}}$ to the target position $\boldsymbol{p}_{\text{target}}$:
\begin{equation}
    \boldsymbol{F}_{\text{target}} = \frac{\boldsymbol{p}_{\text{target}} - \boldsymbol{p}_{\text{current}}}{|\boldsymbol{p}_{\text{target}} - \boldsymbol{p}_{\text{current}}|_2}
    \label{eq:apf_attraction}
\end{equation}

The repulsive force $\boldsymbol{F}_{\text{interceptor}}$ is the sum of forces from all $N$ threats within a predefined threat radius $R_{\text{reach}}$. The force from each threat $i$ is inversely proportional to its distance from the UAV:
\begin{equation}
    \boldsymbol{F}_{\text{interceptor}} = \sum_{i=1}^{N} k_i \cdot \frac{\boldsymbol{p}_{\text{current}} - \boldsymbol{p}_i}{|\boldsymbol{p}_{\text{current}} - \boldsymbol{p}_i|_2}
    \label{eq:apf_repulsion}
\end{equation}
where the gain coefficient $k_i$ increases as the threat gets closer:
\begin{equation}
    k_i = \begin{cases} 
        \frac{R_{\text{reach}}}{|\boldsymbol{p}_{\text{current}} - \boldsymbol{p}_i|_2} & \text{if } |\boldsymbol{p}_{\text{current}} - \boldsymbol{p}_i|_2 \leq R_{\text{reach}} \\
        0 & \text{otherwise}
    \end{cases}
    \label{eq:apf_gain}
\end{equation}

The final expert action vector $\boldsymbol{A}_{\text{APF}}$ is the resultant force, calculated as $\boldsymbol{F}_{\text{total}} = \boldsymbol{F}_{\text{target}} - \lambda \cdot \boldsymbol{F}_{\text{interceptor}}$, where $\lambda$ is a weighting hyperparameter. During data collection, we decompose this total force to generate labels for our network's distinct outputs:
\begin{itemize}
    \item \textbf{Position Guidance Direction Label ($D_{\text{position}}^{\text{label}}$)} is derived directly from $\boldsymbol{F}_{\text{target}}$.
    \item \textbf{Avoidance Direction Label ($D_{\text{avoid}}^{\text{label}}$)} is derived from the normalized sum of repulsive forces, $\hat{\boldsymbol{F}}_{\text{interceptor}}$.
    \item \textbf{Avoidance Urgency Label ($\chi_{\text{avoid}}^{\text{label}}$)} is formulated based on the maximum gain coefficient, $\max(k_i)$, serving as a proxy for the immediacy of the most critical threat.
\end{itemize}
By running numerous simulations, we compile an expert dataset $\mathcal{D} = \{ (S_t, A_t^{\text{label}}) \}_{t=1}^M$, where each $S_t$ is a synchronized sensor-level sample and $A_t^{\text{label}} = \{D_{\text{position}}^{\text{label}}, D_{\text{avoid}}^{\text{label}}, \chi_{\text{avoid}}^{\text{label}}\}$.

\subsection{End-to-End Policy Training via Behavior Cloning}

With the expert dataset $\mathcal{D}$, we train the penetration strategy network $\pi_{\theta}$ using Behavior Cloning (BC). The objective is to minimize the discrepancy between the network's predicted actions and the expert's labels via supervised learning. The network takes the sensor-level state $S_t$ as input and learns a policy $\pi_{\theta}(S_t)$ that mimics the expert's decomposed actions $A_{\text{APF}}$ (equivalent to $A_t^{\text{label}}$).

The learning objective is to find the optimal network parameters $\theta^*$ that minimize a composite loss function over the entire dataset:
\begin{equation}
    \theta^* = \arg\min_{\theta} \mathbb{E}_{(S, A^{\text{label}}) \sim \mathcal{D}} \left[ \mathcal{L}_{\text{total}}(\pi_{\theta}(S), A^{\text{label}}) \right]
    \label{eq:bc_objective}
\end{equation}
The total loss $\mathcal{L}_{\text{total}}$ is a weighted sum of losses for each of the network's outputs, typically using Mean Squared Error (MSE) for the direction vectors and the normalized avoidance urgency coefficient:
\begin{equation}
\begin{split}
    \mathcal{L}_{\text{total}} = &\; w_1 \cdot \mathcal{L}_{\text{MSE}}
        (D_{\text{position}}, D_{\text{position}}^{\text{label}}) \\
    &+ w_2 \cdot \mathcal{L}_{\text{MSE}}
        (D_{\text{avoid}}, D_{\text{avoid}}^{\text{label}}) \\
    &+ w_3 \cdot \mathcal{L}_{\text{MSE}}
        (\chi_{\text{avoid}}, \chi_{\text{avoid}}^{\text{label}})
\end{split}
\end{equation}
Through this process, the network learns to infer the underlying intent of the privileged expert from high-dimensional sensory data alone, thereby achieving robust and responsive ``perception-decision'' capabilities in dynamic environments.
\qs{Because supervision is generated by APF, the learned behavior should be interpreted as APF-informed avoidance under partial observation, not unconstrained threat reasoning. The policy ceiling is therefore bounded by the APF expert, may inherit locally reactive or conservative avoidance tendencies, and depends on the coverage quality of the demonstrations.}

\section{Simulation experiments and analysis}\label{Simulation experiments and analysis}

\subsection{Penetration flight scene design}\label{Penetration flight scene design}

To simulate realistic penetration scenarios, we established a comprehensive flight environment with the following configuration: the UAV starts approximately 70 meters from the target point, with both the UAV and interceptors flying at 8 m/s to represent typical tactical speeds.

We designed a comprehensive test framework consisting of four distinct flight scenarios to evaluate the penetration strategy:

\textbf{Flight Scenario A:} The UAV starts from fixed coordinates [0, 0, 20] (meters), with the target located at either [0, 70, 10] or [0, 70, 30]. Three interceptors are positioned in four predefined groups, with each group containing three coordinated positions. The interceptors select one group as their starting configuration.

\textbf{Flight Scenario B:} To test adaptability, we expanded the interceptor positioning to 12 candidate locations. The three interceptors randomly select any three positions from these 12, creating diverse threat configurations.

\textbf{Flight Scenario C and D:} These scenarios introduce UAV position variability by allowing the UAV to start within a designated area (x: -5 to 5 meters, y: 0, z: 15 to 25 meters). This tests the algorithm's robustness to initial position uncertainties while maintaining the same target and interceptor configurations as previous scenarios.

\begin{table*}
    \centering
    \caption{Penetration flight scene setting}
    \begin{tabular}{m{0.12\textwidth}m{0.2\textwidth}m{0.23\textwidth}m{0.15\textwidth}m{0.15\textwidth}}
    \noalign{\global\arrayrulewidth=1.5pt}
    \hline
    & \textbf{Flight Scenario A} & \textbf{Flight Scenario B} & \textbf{Flight Scenario C} & \textbf{Flight Scenario D} \\
    \noalign{\global\arrayrulewidth=0.4pt}
    \hline
    \textbf{UAV Position} & [0,0,20] & [0,0,20] & [-5\~{}5,0,15\~{}25] & [-5\~{}5,0,15\~{}25] \\
    \hline
    \textbf{Target Position} & [0,70,10] or [0,70,30] & [0,70,10] or [0,70,30] & [0,70,10] or [0,70,30] & [0,70,10] or [0,70,30] \\
    \hline
    \textbf{Interceptors positions} & 4 sets of candidate positions:
    
    \textbf{Set 1:} [2,25,20], [2,23,22], [2,23,18]
    
    \textbf{Set 2:} [2,21,22], [0,21,22], [-2,21,22]
    
    \textbf{Set 3:} [-2,25,20], [-2,23,22], [-5,23,18]
    
    \textbf{Set 4:} [2,21,18], [0,21,18], [-2,21,18] & Choose any 3 starting positions from the following 12 positions:
    
    [2,25,20], [2,23,22], [2,23,18], [2,21,22], [0,21,22], [-2,21,22], [-2,25,20], [-2,23,22], [-5,23,18], [2,21,18], [0,21,18], [-2,21,18] & Same as Flight Scenario A & Same as Flight Scenario B \\
    \noalign{\global\arrayrulewidth=1.5pt}
    \hline
    \end{tabular}
    \setlength{\tabcolsep}{4pt}
    \label{Penetration flight scene setting}
\end{table*}

\begin{figure*}[htbp]
    \centering
    \begin{subfigure}[t]{0.40\textwidth}
        \centering
        \includegraphics[width=\linewidth]{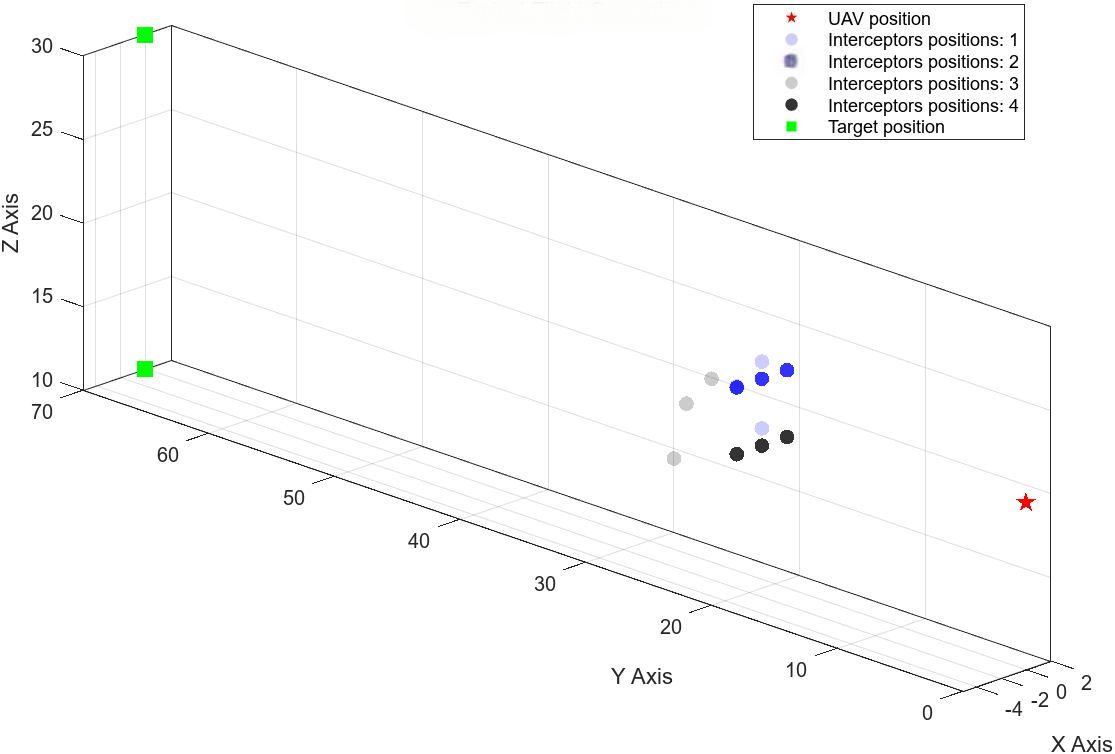}
        \caption{Flight Scenario A}
        \label{Flight Scenario A}
    \end{subfigure}\hfill
    \begin{subfigure}[t]{0.40\textwidth}
        \centering
        \includegraphics[width=\linewidth]{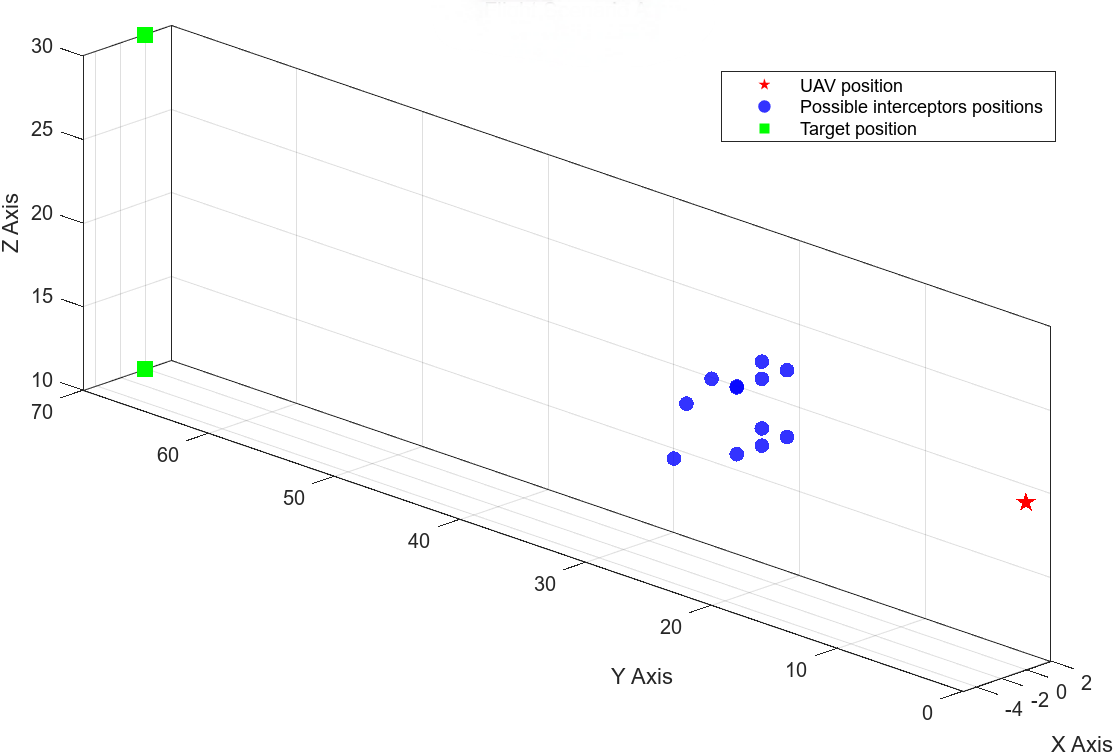}
        \caption{Flight Scenario B}
        \label{Flight Scenario B}
    \end{subfigure}

    \vspace{4mm} 

    \begin{subfigure}[t]{0.40\textwidth}
        \centering
        \includegraphics[width=\linewidth]{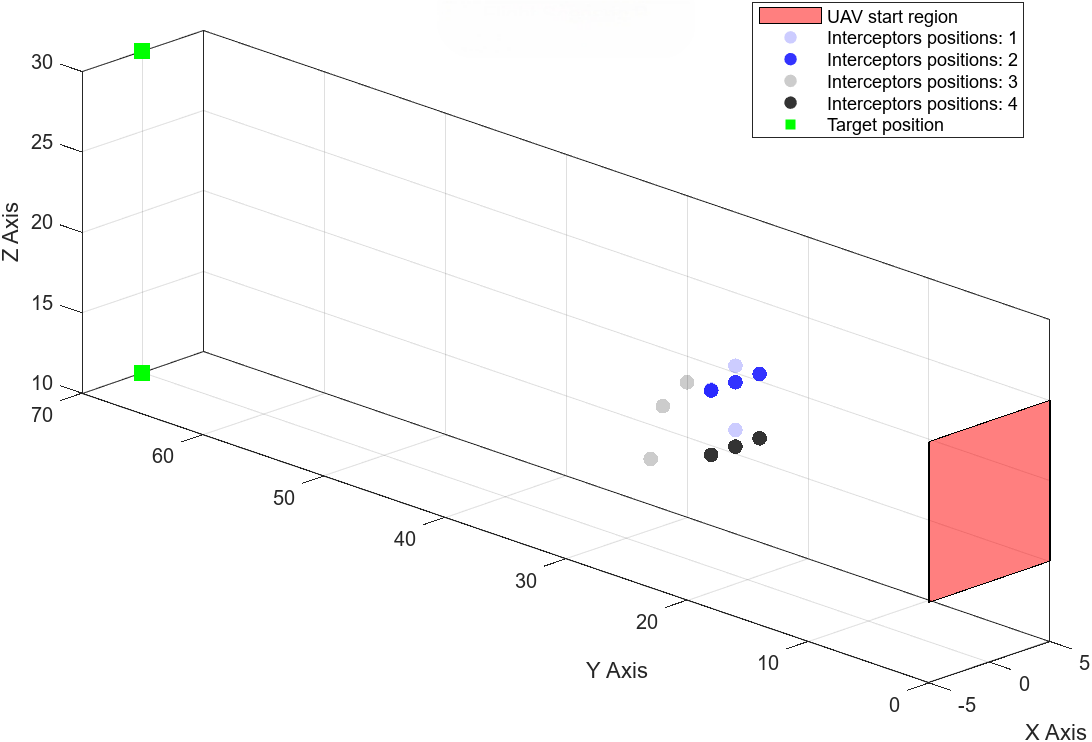}
        \caption{Flight Scenario C}
        \label{Flight Scenario C}
    \end{subfigure}\hfill
    \begin{subfigure}[t]{0.40\textwidth}
        \centering
        \includegraphics[width=\linewidth]{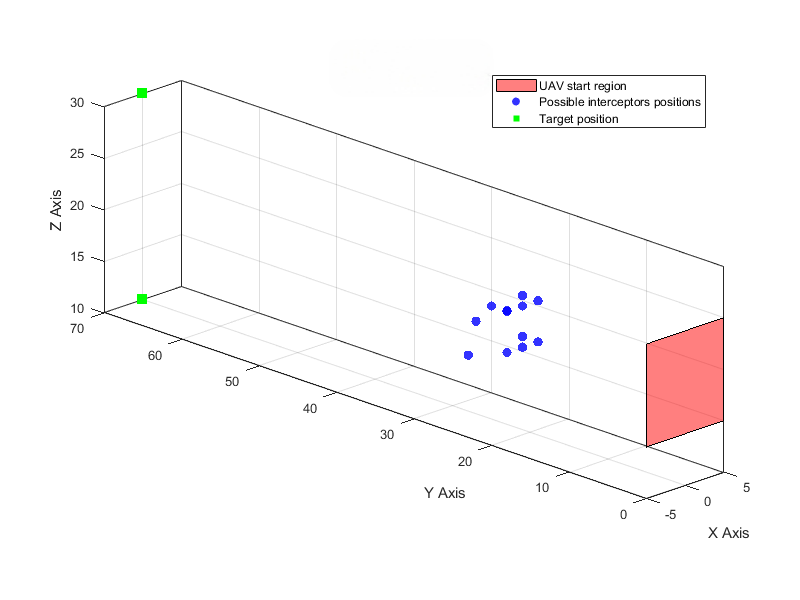}
        \caption{Flight Scenario D}
        \label{Flight Scenario D}
    \end{subfigure}

    \caption{Visualization of four representative flight scenarios used for UAV penetration training and evaluation.}
    \label{fig:flight_scenarios_all}
\end{figure*}

The scenario setup for penetration flight is shown in Figure \ref{Flight Scenario A}, \ref{Flight Scenario B}, \ref{Flight Scenario C}, and \ref{Flight Scenario D}.

The spatial arrangement of interceptors creates diverse threat scenarios: in the Scenario A configuration, interceptors position themselves strategically around the UAV's direct flight path--to the right, above, left, or below--creating challenging interception geometries. Scenario B increases complexity by allowing interceptors to randomly select from 12 candidate positions, while Scenarios C and D further test the system by introducing UAV position uncertainty.

\textbf{Visual environmental factors} significantly influence penetration effectiveness. The RflySim simulation platform offers over 20 distinct terrain types; we selected four representative environments to evaluate the controller's visual perception capabilities:

\begin{table}[htbp]
    \centering
    \small  
    \caption{Map Name and Type}
    \begin{tabular}{p{3.5pc}p{2.8pc}p{2.8pc}p{3.2pc}p{2.8pc}}  
        \noalign{\global\arrayrulewidth=0.4pt}
        \hline
        & \textbf{Map 1} & \textbf{Map 2} & \textbf{Map 3} & \textbf{Map 4} \\
        \hline
        \textbf{Map Name} & LowGPU & Grasslands & Mountain- Terrain Water & OldFactory \\
        \hline
        \textbf{Map Type} & Open Space & Grasslands & Mountains and Lakes & Factory \\
        \hline
    \end{tabular}
    \label{tab:map_name_type}
\end{table}

\begin{figure*}[htbp]
    \centering
    \begin{subfigure}[t]{0.47\textwidth}
        \centering
        \includegraphics[width=\linewidth]{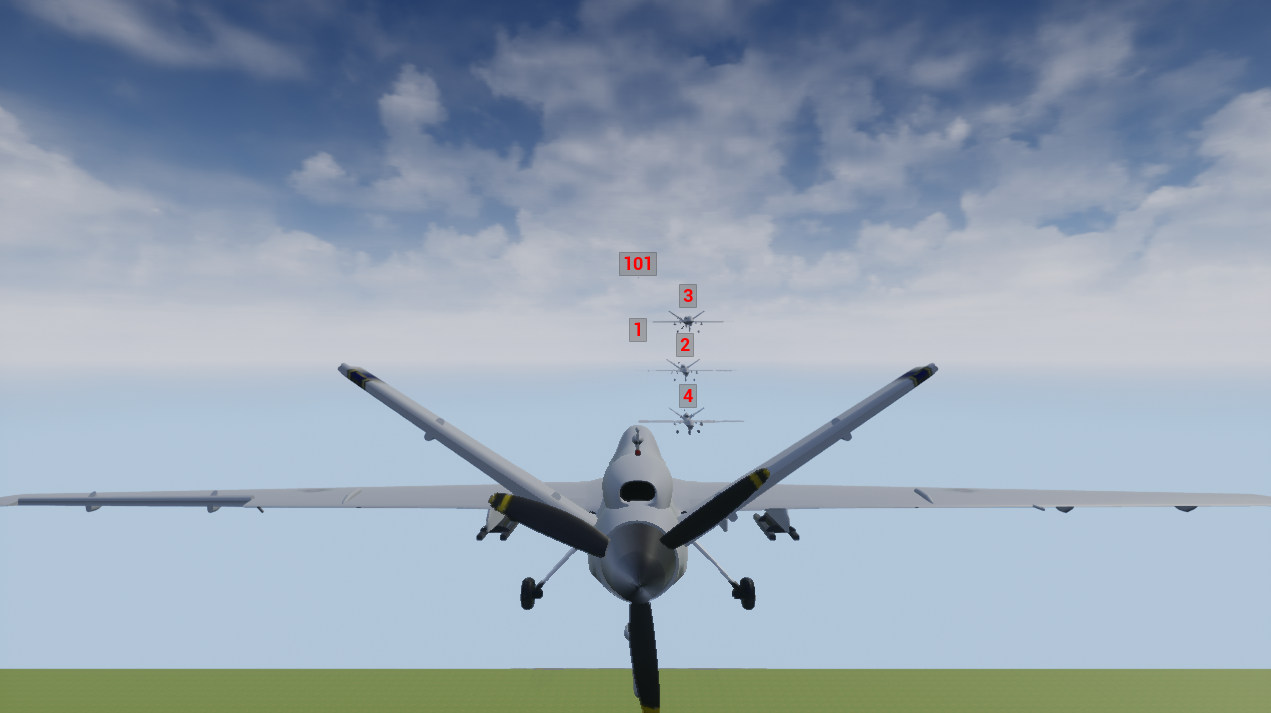}
        \caption{Scenario~1: LowGPU environment}
        \label{chutian1}
    \end{subfigure}\hfill
    \begin{subfigure}[t]{0.47\textwidth}
        \centering
        \includegraphics[width=\linewidth]{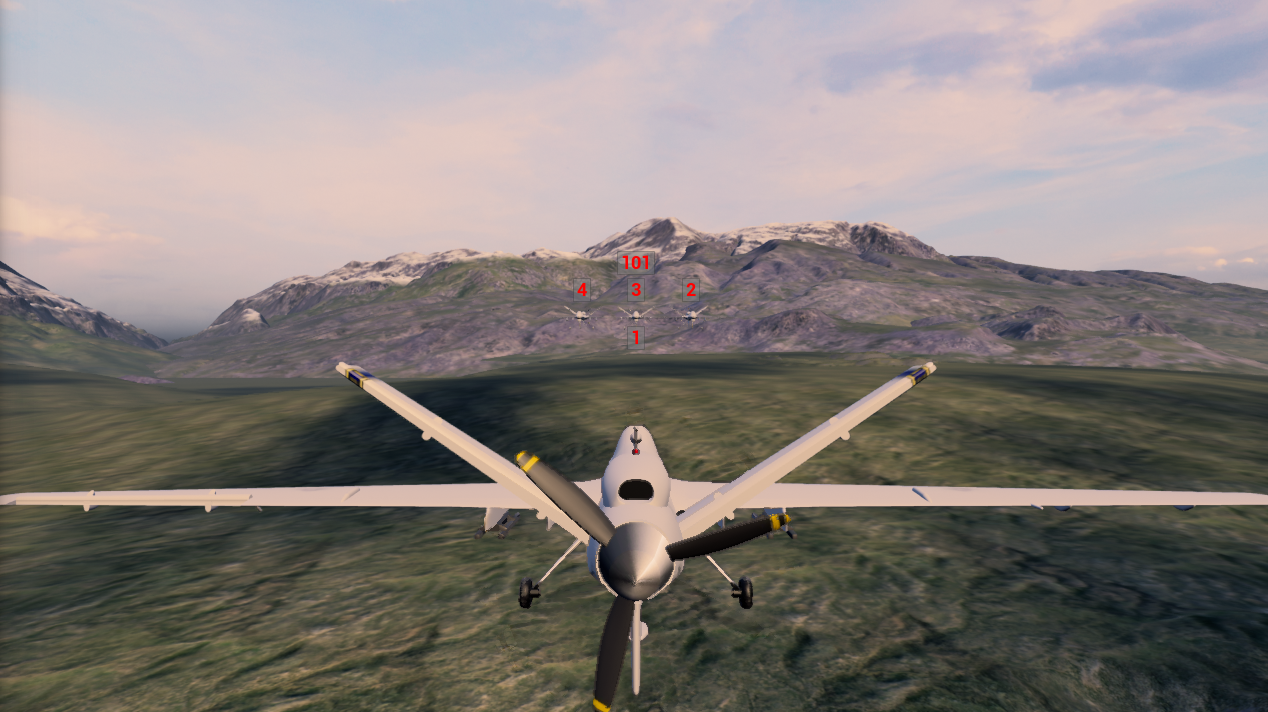}
        \caption{Scenario~2: Grasslands environment}
        \label{chutian2}
    \end{subfigure}

    \vspace{4mm} 

    \begin{subfigure}[t]{0.47\textwidth}
        \centering
        \includegraphics[width=\linewidth]{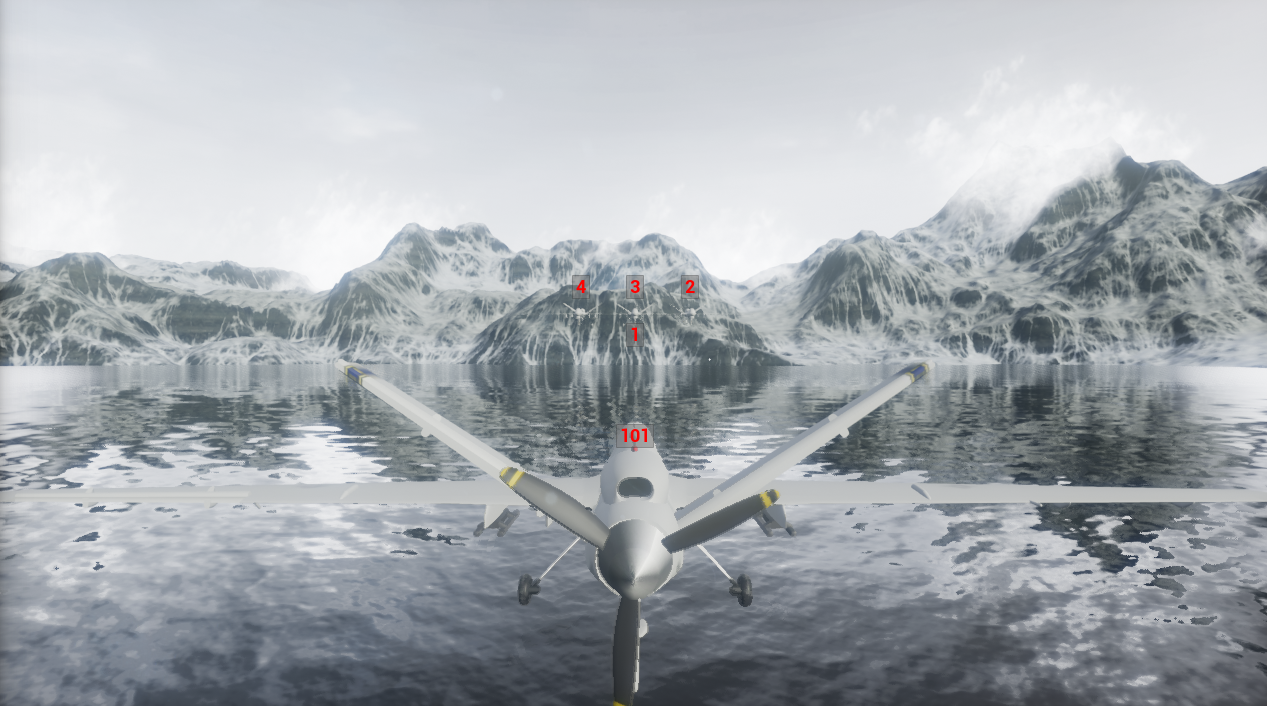}
        \caption{Scenario~3: Mountain–Terrain Water environment}
        \label{chutian3}
    \end{subfigure}\hfill
    \begin{subfigure}[t]{0.47\textwidth}
        \centering
        \includegraphics[width=\linewidth]{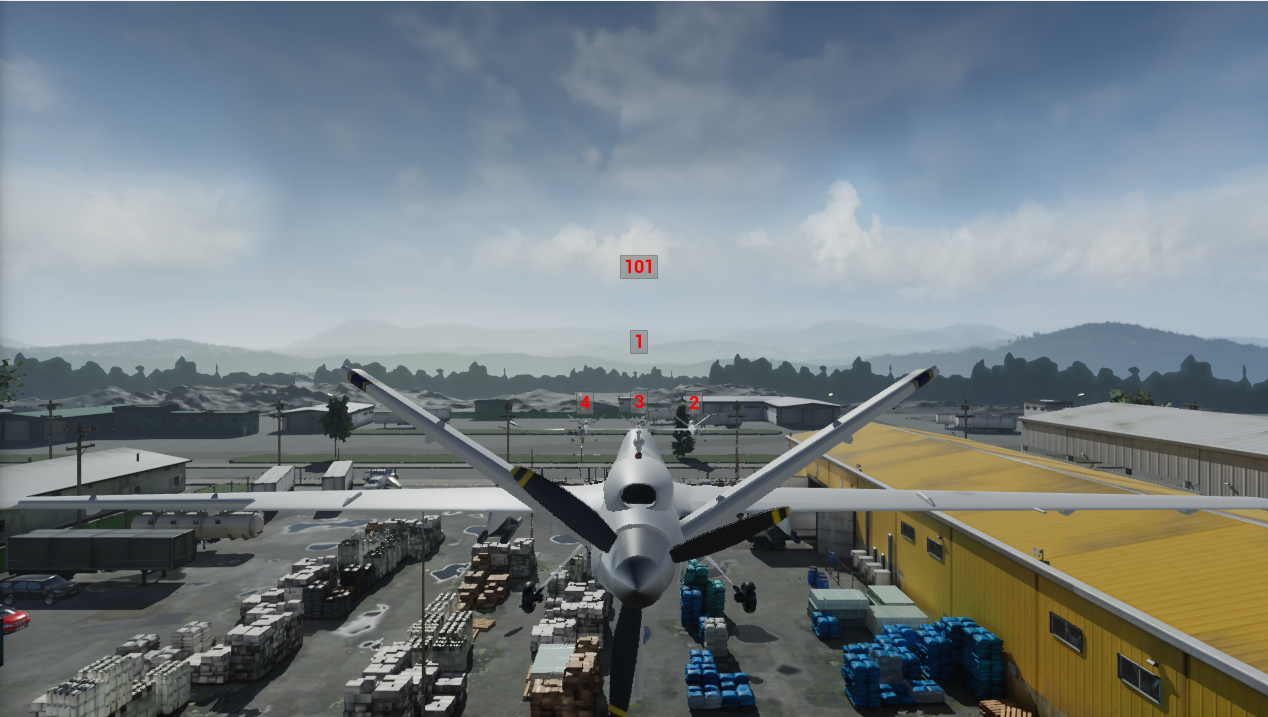}
        \caption{Scenario~4: OldFactory environment}
        \label{chutian4}
    \end{subfigure}

    \caption{Simulation diagrams of four representative flight scenarios used for network training and validation.}
    \label{fig:simulation_flight_scenarios}
\end{figure*}

By combining the four flight scenario types with four distinct visual environments, we created 16 comprehensive test configurations that thoroughly evaluate the penetration strategy's robustness across varying spatial and visual conditions. Figure \ref{fig:simulation_flight_scenarios} illustrates the simulation environments for representative scenarios.









\subsubsection{Design Rationale for Flight Scenarios}

The flight-scenario design is guided by analysis of expert demonstrations (artificial potential field) and randomized trials. Three factors were found to dominate effective penetration-strategy learning:

\begin{enumerate}
  \item \textbf{Engagement distance.} Expert data become sparse beyond about 70\,m, degrading training balance. We therefore focus on an operational window of \(\mathbf{50\text{--}70\,m}\), which preserves sufficient maneuvering space while providing dense, informative penetration states for learning.
  \item \textbf{Directional asymmetry.} Lateral evasion (left/right) is generally more effective and easier to learn than vertical maneuvers, especially when interceptors occupy above/below trajectories. The scenarios are arranged to expose the agent to both lateral-dominant and vertical-challenging interceptions.
  \item \textbf{Visual complexity.} Background clutter strongly affects perception: LowGPU (open) scenes offer low visual interference, whereas grassland, mountain and factory scenes introduce rich distractors. This motivates training with diverse visual domains so the perception module can reliably separate threats from environment features.
\end{enumerate}

\subsection{Construction of expert database based on different penetration flight scenarios}\label{Construction of expert database based on different penetration flight scenarios}

Using the 16 comprehensive flight scenarios, we constructed expert demonstration databases through artificial potential field-guided flights. The data collection utilized high-performance computing hardware: Intel i9-14900K (24 cores), NVIDIA RTX 4070Ti (12GB VRAM), and 64GB system memory. Detailed configuration parameters are presented in Table \ref{Expert database construction}.
\setlength{\arrayrulewidth}{0.4pt} 
\begin{table*}[htbp]
\centering
\caption{Expert database construction related parameter settings} \label{Expert database construction}
\begin{tabular}{p{0.25\linewidth}|p{0.35\linewidth}|p{0.3\linewidth}}
\noalign{\global\arrayrulewidth=1.5pt}
\hline
\noalign{\global\arrayrulewidth=0.4pt}
\textbf{Parameter Name} & \textbf{Parameter Value} & \textbf{Description} \\
\noalign{\global\arrayrulewidth=1.5pt}
\hline
\noalign{\global\arrayrulewidth=0.4pt}

\multicolumn{3}{c}{\textbf{Visual Sensor Parameter Settings}} \\
\hline
Sensor Type & Depth Camera & Type of visual sensor \\
\hline
Number of Sensors & 1 & Number of sensors installed \\
\hline
Mounting Method & Fixed at the Geometric Center of the Aircraft & How the sensor is mounted \\
\hline
Image Pixel Length & 640 & Length of the image in pixels \\
\hline
Image Pixel Width & 480 & Width of the image in pixels \\
\hline
Image Update Frequency & 60 & Image updates 60 times per second \\
\hline
Field of View (FOV) & 90 & Field of view angle in degrees \\
\hline
Sensor Installation Position & [15, 0, 0] & Offset from the aircraft's geometric center along the x-axis, in cm \\
\hline
Sensor Installation Orientation & [0, 0, 0] & Orientation expressed in Euler angles \\
\hline
\multicolumn{3}{c}{\textbf{Parameter settings related to artificial potential field method}} \\
\hline
$R_{\text{reach}}$ & 15 & Threat radius in the artificial potential field method \\
\hline
$\lambda$ & 1 & Parameter in section \ref{Privileged Expert Data Generation via APF} \\
\hline
\multicolumn{3}{c}{\textbf{Parameter settings related to data collection}} \\
\hline
Number of Flights & 50 & Each scenario involves 50 flights, with a total of 800 flights across 16 scenarios \\
\hline
Total Data Capacity & 1000 & Each scenario collects up to 1000 synchronized state-action samples, totaling 16000 samples across 16 scenarios \\
\hline
State Data Size & Position Data: [1, 6] & Position data includes the UAV's position and target position \\
& Image Data: [1, 24, 224, 224] & Image data includes 24 consecutive frames of visual sensor data; each frame is resized from 480×640 to 224×224 \\
\hline
Action Data Size & Guidance Direction Vector: [1, 3] & Direction vector for position guidance \\
& Avoidance Direction Vector: [1, 3] & Direction vector for avoidance \\
& Avoidance Urgency: [1] & Normalized avoidance urgency coefficient in $[0,1]$ indicating the urgency of avoidance \\
\hline
Data Type & Float32 & All data is stored in 32-bit floating-point format \\
\noalign{\global\arrayrulewidth=1.5pt}
\hline
\noalign{\global\arrayrulewidth=0.4pt}
\end{tabular}
\end{table*}

The data collection process generated substantial datasets: each of the 16 flight scenarios produced approximately 6.6 GB of expert demonstration data, resulting in a comprehensive dataset totaling 105 GB. \qs{It is important to distinguish raw trajectories, sampled decision timestamps, and stored supervised samples. The simulator produced 800 complete flights (50 per scenario), which were sampled at decision timestamps. Each stored sample is one synchronized state-action pair containing position data, a 24-frame depth stack, and APF-derived labels. Thus, 16000 refers to stored supervised samples, not complete trajectories or individual frames; the total frame count is much larger, whereas the number of trajectories is 800.} 


\subsection{Network Training and Test}\label{sec:network_training_test}

\subsubsection{Network Training Design}\label{subsec:network_training_design}

To comprehensively evaluate the proposed End-to-End ''Perception–Decision'' UAV Penetration Strategy Network and validate its effectiveness through ablation studies and comparative analysis, 
we implemented a systematic training strategy involving multiple network architectures, categorized as follows:

\paragraph{(1) Full Proposed Network}
\begin{itemize}
    \item \textbf{Our Network (End-to-End ``Perception–Decision'' UAV Penetration Strategy Network)}: 
    The complete proposed architecture integrating the \textbf{Visual Feature Extraction Module (VFEM)}, 
    \textbf{Positional Time-Series Prediction Module (PTSPM)}, and 
    \textbf{Adaptive Dual-Vector Fusion Control (ADVFC)}. 
    This configuration serves as the baseline for all subsequent comparisons.
\end{itemize}

\paragraph{(2) Ablation Study Networks}
\begin{itemize}
    \item \textbf{Our Network without PTSPM}: 
    Used to evaluate the contribution of the positional time-series prediction module, 
    which fuses perception and trajectory features.
    \item \textbf{Our Network without Adaptive Dual-Vector Fusion Control}: 
    Used to assess the impact of the adaptive control mechanism in decision output and stability.
    \item \textbf{VFEM Replacement Networks}: 
    Used to validate the superiority of the proposed visual feature extraction design by replacing VFEM with classical visual backbones. These variants include:
    \begin{itemize}
        \item Our network with \textbf{LeNet}
        \item Our network with \textbf{AlexNet}
        \item Our network with \textbf{VGG}
        \item Our network with \textbf{GoogLeNet}
        \item Our network with \textbf{ResNet}
    \end{itemize}
    
\end{itemize}

\paragraph{(3) Comparative Baseline Networks (from existing literature)}
To highlight the advantages of the proposed architecture,
we further compared it with representative perception–decision networks widely used in UAV path planning and vision tasks \cite{bhattacharya_vision_2024}:
\begin{itemize}
    \item \textbf{ViT+LSTM}: Vision Transformer with LSTM integration.
    \item \textbf{ViT}: Standalone Vision Transformer.
    \item \textbf{UNet+LSTM}: U-Net architecture combined with LSTM.
    \item \textbf{LSTMnet}: Pure LSTM-based sequential network.
    \item \textbf{ConvNet}: Conventional CNN-based perception model.
\end{itemize}
\qs{These baselines were retained to test whether the GRU-based temporal branch provides a better efficiency-performance trade-off than heavier recurrent or more generic perception-decision alternatives.}

\paragraph{(4) Deep Reinforcement Learning Baseline}
\qs{To position the proposed method relative to reinforcement learning, we added a Deep Deterministic Policy Gradient (DDPG) baseline. The DDPG agent uses the same perception--decision architecture as the full proposed network (VFEM + PTSPM + ADVFC) but is trained by an actor--critic scheme with terminal rewards and shaping terms for heading consistency and evasive maneuvers. This comparison tests whether the same high-dimensional visual policy can be trained effectively by direct trial-and-error RL; under the current setting, stable convergence remained difficult.}
\qs{A* and MPC are not included as direct numerical baselines because they require a different information interface. A* assumes explicit map or threat-occupancy structure, while MPC requires observable state and a predictive dynamics model. Adding privileged state estimation or handcrafted interfaces would change the problem definition and weaken fairness relative to the partial-observation depth-input setting. Accordingly, APF is retained as the model-based expert reference, DLM as a naive geometric reference, and DDPG as the learning-based baseline sharing the same observation and architecture family.}

\paragraph{\textbf{Training Strategy:}}

To evaluate data diversity impact and cross-environmental robustness, we implemented progressive training stages:

\textbf{Stage 1 – Environment-Group Training:}  
All architectures were first trained on four combined datasets, each corresponding to a distinct environmental category (LowGPU, Grasslands, Mountain–Terrain Water, and OldFactory).  
Within each group, scenario independence was maintained to evaluate cross-environment generalization under consistent environmental conditions.  
Each network was trained for \textbf{2000 epochs} during this stage.

\textbf{Stage 2 – Comprehensive Integration:}  
In the second stage, all networks were trained on the full \textbf{105 GB} dataset comprising all 16 flight scenarios, allowing the model to capture maximum cross-scenario and cross-visual domain diversity.  
This stage focused on learning a unified representation adaptable to all spatial and perceptual variations, with each network trained for \textbf{8000 epochs}.

\textbf{Hardware Configuration:}  
All training experiments were conducted using a high-performance computing platform equipped with an \textbf{AMD EPYC 9354 CPU (16 cores)}, \textbf{NVIDIA RTX 4090 GPU (25.2 GB VRAM)}, and \textbf{240 GB system RAM}, ensuring efficient large-scale dataset processing and stable convergence.

\textbf{Training Hyperparameters:} All networks employed consistent settings: batch size of 64, Adam optimizer with 0.001 initial learning rate, and MSE loss functions for both position and visual processing modules. \qs{Besides these training settings, the deployment-side ADVFC coefficients were fixed to $\alpha_{\mathrm{opt}} = [0.2, 1.2, 0.2, 0.3]$, corresponding to the threat-activation threshold, minimum avoidance magnitude, urgency damping, and temporal smoothing term. They were tuned in preliminary simulations and then fixed for all runs. Their role is to suppress overly stiff frame-wise maneuvers while preserving avoidance responsiveness; the reported setting was selected as a practical compromise among mission convergence, maneuver stability, and reproducibility.} 
\qs{The training schedule was chosen to balance performance and computation. Because the task combines adversarial scenarios, partial visual observation, and sequence input, the main challenge is stable convergence across diverse environments rather than conventional static-task overfitting. The two-stage schedule with multi-scenario and cross-environment data was therefore used to improve robustness and reduce dependence on any single visual pattern.}


\textbf{Training Convergence Analysis:}

The convergence performance of the proposed End-to-End ``Perception–Decision'' UAV Penetration Strategy Network was evaluated across four representative training environments: \textbf{LowGPU}, \textbf{Grasslands}, \textbf{Mountain–Terrain Water}, and \textbf{OldFactory}. 
For each environment, the network was trained under Stage~1 settings, and its final convergence behavior was analyzed using the average loss values from the last 10\% of training iterations. 
The detailed quantitative results are presented in Table~\ref{tab:convergence_part1} and Table~\ref{tab:convergence_part2}, which summarize the loss convergence of position, avoidance, and control metrics across different architectures and environments.

\begin{table*}[htbp]
\centering
\caption{Convergence of average loss value for the last 10\% training data (Part I: Our network and ablation variants)}
\label{tab:convergence_part1}
\renewcommand{\arraystretch}{1.1}
\setlength{\tabcolsep}{4pt}
\begin{tabular}{l|l|ccc}
\noalign{\global\arrayrulewidth=1.2pt}\hline
\textbf{Network Architecture} & \textbf{Training Stage} &
$\mathbf{Loss_{D_{pos}}}$ & $\mathbf{Loss_{D_{avoid}}}$ & $\mathbf{Loss_{\chi_{avoid}}}$ \\
\hline
\multirow{5}{*}{Our Network (Full)} 
& Stage~1--LowGPU & $6.73\!\times\!10^{-5}$ & $7.02\!\times\!10^{-4}$ & $6.01\!\times\!10^{-4}$ \\
& Stage~1--Grasslands & $7.22\!\times\!10^{-5}$ & $3.62\!\times\!10^{-3}$ & $2.01\!\times\!10^{-3}$ \\
& Stage~1--Mountain & $1.20\!\times\!10^{-4}$ & $5.63\!\times\!10^{-2}$ & $1.60\!\times\!10^{-2}$ \\
& Stage~1--OldFactory & $6.84\!\times\!10^{-5}$ & $8.18\!\times\!10^{-4}$ & $8.20\!\times\!10^{-4}$ \\
& Stage~2--Comprehensive & $4.99\!\times\!10^{-6}$ & $1.39\!\times\!10^{-2}$ & $5.92\!\times\!10^{-3}$ \\
\hline
\multirow{5}{*}{Our Network w/o PTSPM} 
& Stage~1--LowGPU & $7.12\!\times\!10^{-5}$ & $1.86\!\times\!10^{-3}$ & $1.52\!\times\!10^{-3}$ \\
& Stage~1--Grasslands & $7.89\!\times\!10^{-5}$ & $4.23\!\times\!10^{-3}$ & $2.57\!\times\!10^{-3}$ \\
& Stage~1--Mountain & $1.35\!\times\!10^{-4}$ & $6.79\!\times\!10^{-2}$ & $1.92\!\times\!10^{-2}$ \\
& Stage~1--OldFactory & $7.46\!\times\!10^{-5}$ & $1.68\!\times\!10^{-3}$ & $1.35\!\times\!10^{-3}$ \\
& Stage~2--Comprehensive & $5.68\!\times\!10^{-6}$ & $1.76\!\times\!10^{-2}$ & $7.23\!\times\!10^{-3}$ \\
\hline
\multirow{5}{*}{Our Network w/o ADVFC}
& Stage~1--LowGPU & $6.89\!\times\!10^{-5}$ & $8.45\!\times\!10^{-4}$ & $7.89\!\times\!10^{-4}$ \\
& Stage~1--Grasslands & $7.57\!\times\!10^{-5}$ & $3.89\!\times\!10^{-3}$ & $2.23\!\times\!10^{-3}$ \\
& Stage~1--Mountain & $1.27\!\times\!10^{-4}$ & $5.83\!\times\!10^{-2}$ & $1.68\!\times\!10^{-2}$ \\
& Stage~1--OldFactory & $7.12\!\times\!10^{-5}$ & $9.23\!\times\!10^{-4}$ & $8.57\!\times\!10^{-4}$ \\
& Stage~2--Comprehensive & $5.23\!\times\!10^{-6}$ & $1.45\!\times\!10^{-2}$ & $6.23\!\times\!10^{-3}$ \\
\hline
\multirow{5}{*}{Our Network + LeNet}
& Stage~1--LowGPU & $1.52\!\times\!10^{-4}$ & $5.23\!\times\!10^{-2}$ & $3.46\!\times\!10^{-2}$ \\
& Stage~1--Grasslands & $1.68\!\times\!10^{-4}$ & $6.12\!\times\!10^{-2}$ & $4.23\!\times\!10^{-2}$ \\
& Stage~1--Mountain & $2.23\!\times\!10^{-4}$ & $9.57\!\times\!10^{-2}$ & $6.79\!\times\!10^{-2}$ \\
& Stage~1--OldFactory & $1.46\!\times\!10^{-4}$ & $4.89\!\times\!10^{-2}$ & $3.12\!\times\!10^{-2}$ \\
& Stage~2--Comprehensive & $1.23\!\times\!10^{-5}$ & $5.68\!\times\!10^{-2}$ & $3.89\!\times\!10^{-2}$ \\
\noalign{\global\arrayrulewidth=1.2pt}\hline
\end{tabular}
\end{table*}

\begin{table*}[htbp]
\centering
\caption{Convergence of average loss value for the last 10\% training data (Part II: Backbone and baseline networks)}
\label{tab:convergence_part2}
\renewcommand{\arraystretch}{1.1}
\setlength{\tabcolsep}{4pt}
\begin{tabular}{l|l|ccc}
\noalign{\global\arrayrulewidth=1.2pt}\hline
\textbf{Network Architecture} & \textbf{Training Stage} &
$\mathbf{Loss_{D_{pos}}}$ & $\mathbf{Loss_{D_{avoid}}}$ & $\mathbf{Loss_{\chi_{avoid}}}$ \\
\hline
Our Network + AlexNet & Stage~2--Comprehensive & $9.88\!\times\!10^{-6}$ & $4.23\!\times\!10^{-2}$ & $2.89\!\times\!10^{-2}$ \\
Our Network + VGG & Stage~2--Comprehensive & $7.89\!\times\!10^{-6}$ & $2.68\!\times\!10^{-2}$ & $2.01\!\times\!10^{-2}$ \\
Our Network + GoogLeNet & Stage~2--Comprehensive & $6.23\!\times\!10^{-6}$ & $1.79\!\times\!10^{-2}$ & $1.35\!\times\!10^{-2}$ \\
Our Network + ResNet & Stage~2--Comprehensive & $5.57\!\times\!10^{-6}$ & $1.23\!\times\!10^{-2}$ & $1.01\!\times\!10^{-2}$ \\
ViT+LSTM & Stage~2--Comprehensive & $8.23\!\times\!10^{-6}$ & $3.12\!\times\!10^{-2}$ & $2.34\!\times\!10^{-2}$ \\
ViT & Stage~2--Comprehensive & $1.12\!\times\!10^{-5}$ & $5.01\!\times\!10^{-2}$ & $3.57\!\times\!10^{-2}$ \\
UNet+LSTM & Stage~2--Comprehensive & $9.23\!\times\!10^{-6}$ & $3.79\!\times\!10^{-2}$ & $2.78\!\times\!10^{-2}$ \\
LSTMnet & Stage~2--Comprehensive & $1.01\!\times\!10^{-5}$ & $4.23\!\times\!10^{-2}$ & $3.12\!\times\!10^{-2}$ \\
ConvNet & Stage~2--Comprehensive & $1.18\!\times\!10^{-5}$ & $5.35\!\times\!10^{-2}$ & $3.89\!\times\!10^{-2}$ \\
\noalign{\global\arrayrulewidth=1.2pt}\hline
\end{tabular}
\end{table*}

\textbf{Convergence Analysis Summary:}

Overall training convergence across all architectures indicates stable position loss $D_{\mathrm{position}}$, suggesting that spatial reasoning is less affected by network variations. In contrast, avoidance-related losses ($D_{\mathrm{avoid}}$, $\chi_{\mathrm{avoid}}$) exhibit higher sensitivity to environmental complexity, particularly in the Mountain--Terrain Water scenario, which poses significant visual challenges. 

These results confirm that visual perception dominates convergence difficulty, while the two-stage training strategy effectively improves overall stability and cross-environment generalization.

\subsubsection{Comprehensive Penetration Performance Evaluation}\label{subsec:penetration_performance_eval}

\textbf{Testing Methodology:}

We conducted extensive penetration testing across all 14 network architectures on 16 flight scenarios spanning 4 distinct map environments (LowGPU, Grasslands, Mountain--Terrain Water, OldFactory). Each scenario involved 100 independent flight trials, with penetration success defined as reaching the target location without collision. Testing utilized Intel Core i9-14900K (24 cores), NVIDIA RTX 4070Ti (12GB VRAM), and 64GB RAM. The evaluation encompasses \textbf{22,400 individual flight tests} ($14$ architectures $\times$ $16$ scenarios $\times$ $100$ trials), providing statistically robust performance characterization.

\paragraph{Overall Performance Comparison}

Table~\ref{tab:overall_success_rate} presents the average penetration success rates across all 16 scenarios for each architecture, benchmarked against the Artificial Potential Field (APF) expert method and Direct Line Method (DLM) baseline.

\begin{table*}[htbp]
    \centering
    \caption{Overall average penetration success rate comparison across all architectures}
    \label{tab:overall_success_rate}
    \begin{tabular}{l|c|c}
        \hline
        \textbf{Network Architecture} & \textbf{Success Rate} & \textbf{Performance Tier} \\
        \hline
        \multicolumn{3}{c}{\textit{Benchmark Methods}} \\
        \hline
        Artificial Potential Field (APF) & 0.99 & Expert Baseline \\
        Direct Line Method (DLM) & 0.17 & Naive Baseline \\
        \hline
        \multicolumn{3}{c}{\textit{Tier 1: Superior Performance (Success Rate $>$ 0.85)}} \\
        \hline
        \textbf{Our Network (Full)} & \textbf{0.93} & \textbf{Best} \\
        Our Network + ResNet & 0.89 & Tier 1 \\
        Our Network w/o ADVFC & 0.88 & Tier 1 \\
        \hline
        \multicolumn{3}{c}{\textit{Tier 2: Good Performance (0.70 -- 0.85)}} \\
        \hline
        Our Network + GoogLeNet & 0.82 & Tier 2 \\
        Our Network w/o PTSPM & 0.78 & Tier 2 \\
        ViT+LSTM & 0.75 & Tier 2 \\
        \hline
        \multicolumn{3}{c}{\textit{Tier 3: Moderate Performance (0.50 -- 0.70)}} \\
        \hline
        Our Network + VGG & 0.67 & Tier 3 \\
        UNet+LSTM & 0.63 & Tier 3 \\
        ViT & 0.61 & Tier 3 \\
        Our Network + AlexNet & 0.58 & Tier 3 \\
        LSTMnet & 0.52 & Tier 3 \\
        \hline
        \multicolumn{3}{c}{\textit{Tier 4: Limited Performance (Success Rate $<$ 0.50)}} \\
        \hline
        ConvNet & 0.46 & Tier 4 \\
        Our Network + LeNet & 0.42 & Tier 4 \\
        \qs{DDPG (RL Baseline)} & \qs{0.26} & \qs{Tier 4} \\
        \hline
    \end{tabular}
\end{table*}

\begin{figure*}[htbp]
    \centering
    \includegraphics[width=0.95\linewidth]{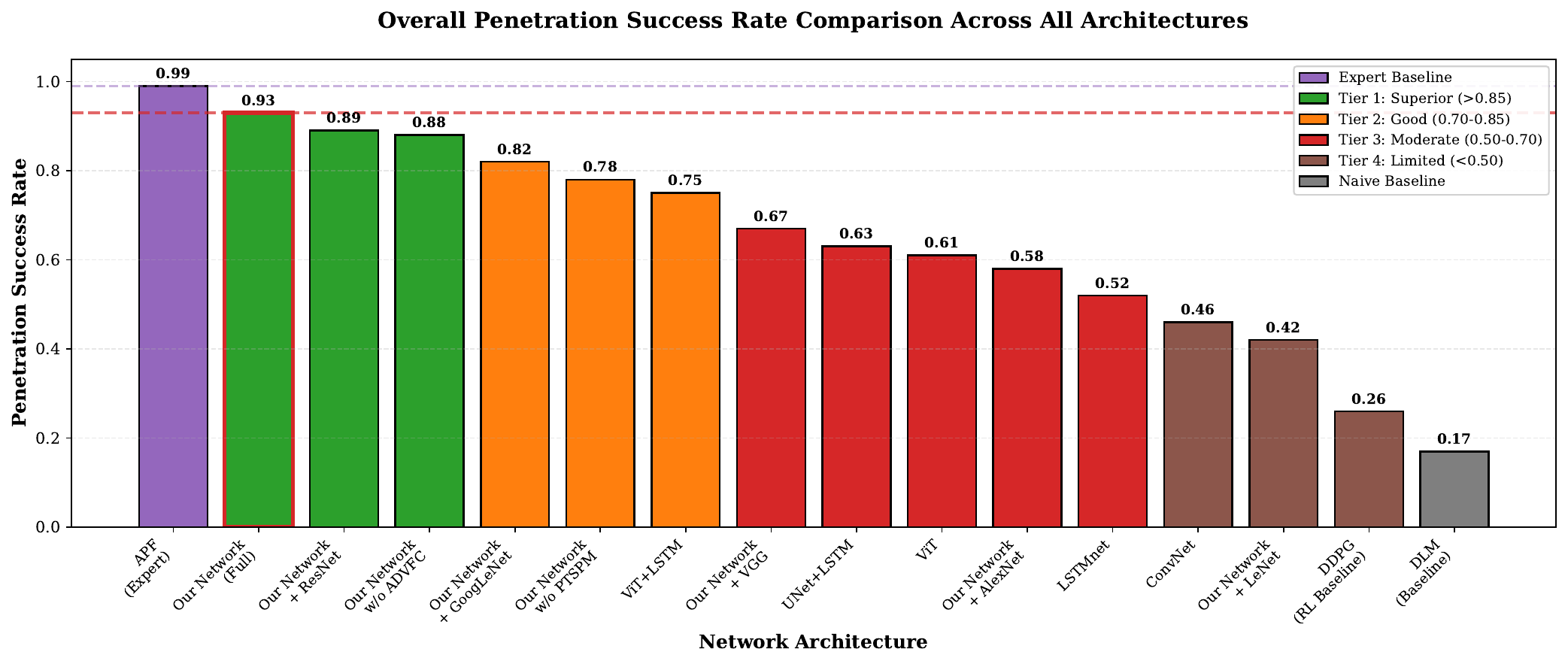}
    \caption{Overall penetration success rate comparison. Our proposed network achieves 0.93 success rate, approaching expert-level performance (APF: 0.99) while substantially outperforming all baseline methods. Color gradient indicates performance tiers.}
    \label{fig:overall_success_comparison}
\end{figure*}

Figure~\ref{fig:overall_success_comparison} visualizes the performance hierarchy across all architectures, highlighting the substantial advantages of our proposed network.

\textbf{Performance Analysis:}

The proposed End-to-End ``Perception--Decision'' Network demonstrates high task success and stability across diverse penetration environments, achieving performance close to the expert APF benchmark. Results show that integrating perception, trajectory prediction, and adaptive control modules effectively enhances decision accuracy and robustness.

Architectural comparisons indicate that vision encoders play a dominant role in overall performance, while temporal modeling and control fusion contribute to stability in dynamic environments. The VFEM-based design consistently outperforms general-purpose encoders, confirming its effectiveness in extracting penetration-relevant visual features. 

Furthermore, ablation results highlight that the PTSPM module significantly improves trajectory understanding, whereas the ADVFC module primarily refines control precision. Overall, the integrated framework achieves a strong balance between perception and decision-making, enabling near-expert penetration capability with efficient computation.

\qs{The DDPG reinforcement-learning baseline reaches only 0.26 overall success, far below the proposed imitation-learning method. This indicates that, for the present high-dimensional visual policy, direct trial-and-error RL is difficult to stabilize without more specialized reward design and hierarchical training. Under this setting, APF-guided behavior cloning is more stable and sample efficient.}

\paragraph{Cross-Environment Robustness Analysis}

To evaluate robustness across diverse operational conditions, we analyzed per-environment success rates for all architectures. Table~\ref{tab:cross_env_performance} presents detailed performance breakdown across the four map environments.

\begin{table*}[htbp]
    \centering
    \caption{Cross-environment penetration success rate analysis}
    \label{tab:cross_env_performance}
    \begin{tabular}{l|cccc|c|c}
        \hline
        \textbf{Network Architecture} & \textbf{LowGPU} & \textbf{Grasslands} & \textbf{Mountain--Water} & \textbf{OldFactory} & \textbf{Mean} & \textbf{Std Dev} \\
        \hline
        \multicolumn{7}{c}{\textit{Tier 1: Excellent Robustness (Std Dev $<$ 0.08, Mean $>$ 0.88)}} \\
        \hline
        \textbf{Our Network (Full)} & \textbf{0.95} & \textbf{0.94} & \textbf{0.96} & \textbf{0.88} & \textbf{0.93} & \textbf{0.06} \\
        Our Network + ResNet & 0.85 & 0.89 & 0.87 & 0.97 & 0.89 & 0.07 \\
        \hline
        \multicolumn{7}{c}{\textit{Tier 2: Good Robustness (Std Dev $<$ 0.12, Mean $>$ 0.70)}} \\
        \hline
        Our Network w/o ADVFC & 0.91 & 0.87 & 0.89 & 0.85 & 0.88 & 0.09 \\
        Our Network + GoogLeNet & 0.84 & 0.78 & 0.81 & 0.86 & 0.82 & 0.10 \\
        ViT+LSTM & 0.72 & 0.68 & 0.76 & 0.84 & 0.75 & 0.11 \\
        \hline
        \multicolumn{7}{c}{\textit{Tier 3: Moderate Robustness (Std Dev $<$ 0.18, Mean $>$ 0.55)}} \\
        \hline
        Our Network w/o PTSPM & 0.81 & 0.54 & 0.79 & 0.75 & 0.72 & 0.15 \\
        Our Network + VGG & 0.69 & 0.65 & 0.58 & 0.76 & 0.67 & 0.14 \\
        UNet+LSTM & 0.68 & 0.56 & 0.61 & 0.67 & 0.63 & 0.16 \\
        ViT & 0.64 & 0.58 & 0.62 & 0.61 & 0.61 & 0.17 \\
        Our Network + AlexNet & 0.61 & 0.74 & 0.28 & 0.69 & 0.58 & 0.22 \\
        LSTMnet & 0.56 & 0.47 & 0.51 & 0.54 & 0.52 & 0.18 \\
        \multicolumn{7}{c}{\textit{Tier 4: Limited Robustness (High variance or low mean)}} \\
        \hline
        ConvNet & 0.50 & 0.43 & 0.38 & 0.54 & 0.46 & 0.20 \\
        Our Network + LeNet & 0.05 & 0.62 & 0.68 & 0.58 & 0.48 & 0.28 \\
        \qs{DDPG (RL Baseline)} & \qs{0.30} & \qs{0.25} & \qs{0.19} & \qs{0.28} & \qs{0.26} & \qs{0.06} \\
        \hline
    \end{tabular}
\end{table*}

\begin{figure*}[htbp]
    \centering
    \includegraphics[width=0.95\linewidth]{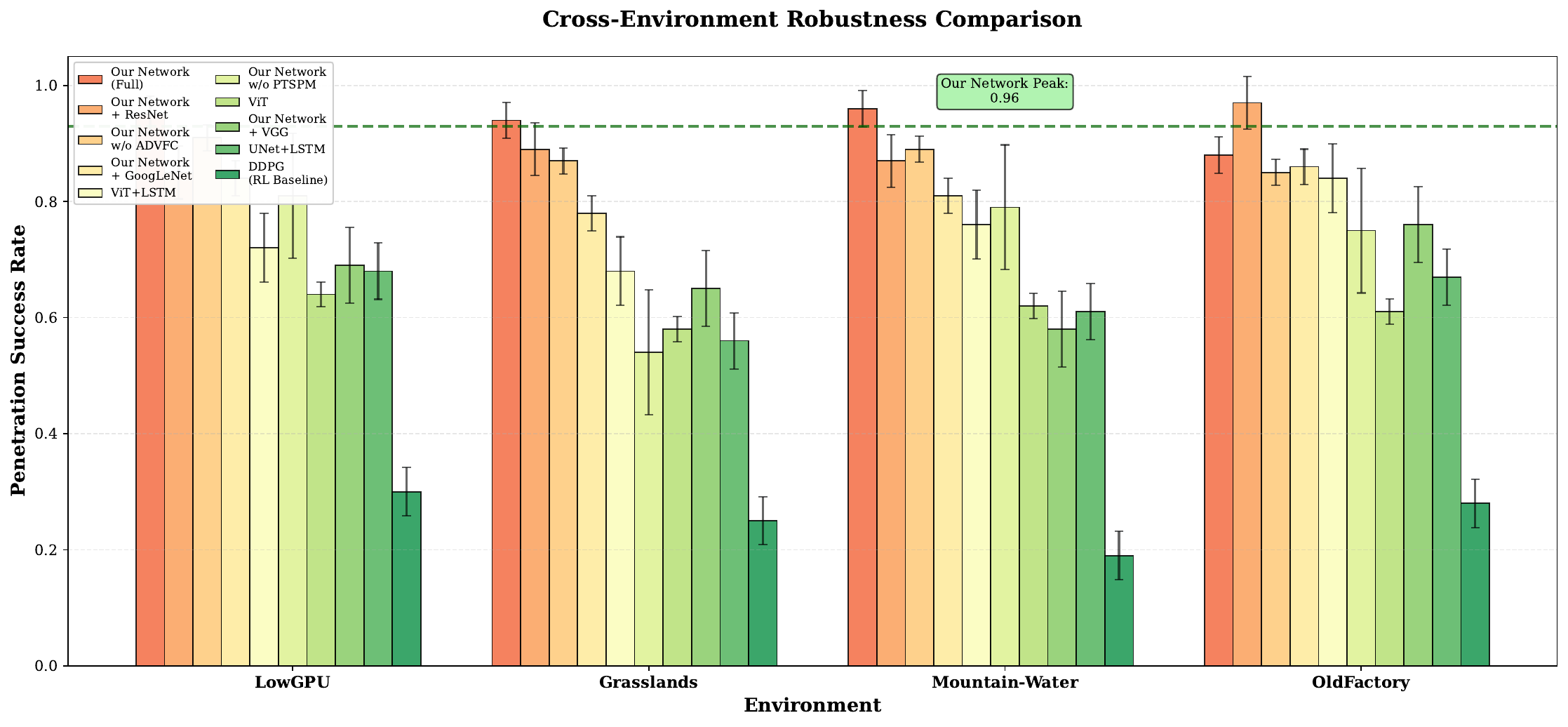}
    \caption{Cross-environment robustness comparison. Our network maintains consistently high performance across all environments (mean: 0.93, std: 0.06), demonstrating exceptional adaptability to diverse visual conditions and terrain complexities. Error bars indicate standard deviation across scenarios within each environment.}
    \label{fig:cross_env_robustness}
\end{figure*}

Figure~\ref{fig:cross_env_robustness} visualizes the performance consistency across environments, highlighting our network's superior adaptability.

\textbf{Robustness Performance Analysis:}

The proposed network maintains stable performance across diverse visual and environmental conditions, achieving consistent success rates in all four representative scenarios. This indicates strong robustness and adaptability to varying terrain, lighting, and background complexity within the studied operating regime.

\qs{This pattern is consistent with the visual-complexity factor in Section 6.1.1. For several non-specialized baselines, perceptual difficulty generally increases from LowGPU to Grasslands to Mountain--Terrain Water, as seen in ConvNet (0.50, 0.43, 0.38) and DDPG (0.30, 0.25, 0.19). OldFactory differs slightly because its regular geometry can be easier to parse than unstructured natural backgrounds. The proposed network remains stable across all four environments, indicating that the VFEM--PTSPM combination captures threat-relevant depth geometry rather than map-specific appearance.}

Compared with other architectures, transformer-based encoders show higher robustness than conventional CNN or recurrent models, confirming the advantage of global attention mechanisms in complex visual contexts. However, the integration of temporal reasoning and adaptive control remains essential for maintaining stability under dynamic and adversarial conditions.

Ablation results further demonstrate that the PTSPM module contributes significantly to robustness by improving spatial–temporal consistency, while ADVFC mainly refines control precision with minor influence on overall stability. VFEM-based perception design effectively mitigates environment-specific overfitting, providing reliable feature extraction across heterogeneous scenes.

Overall, the results validate the effectiveness of the two-stage training strategy in enhancing robustness, as exposure to multi-environment data enables the model to generalize effectively under diverse operational conditions.

\qs{The DDPG baseline also shows weak cross-environment robustness, with success rates of 0.30, 0.25, 0.19, and 0.28 in the four environments. The particularly low result in Mountain--Terrain Water further suggests that, under the present reward design and training setup, direct RL struggles to learn stable perception--decision mappings for this high-dimensional policy.}

\paragraph{Environment-Specific Performance Analysis}

\begin{figure*}[htbp]
    \centering
    \includegraphics[width=0.98\linewidth]{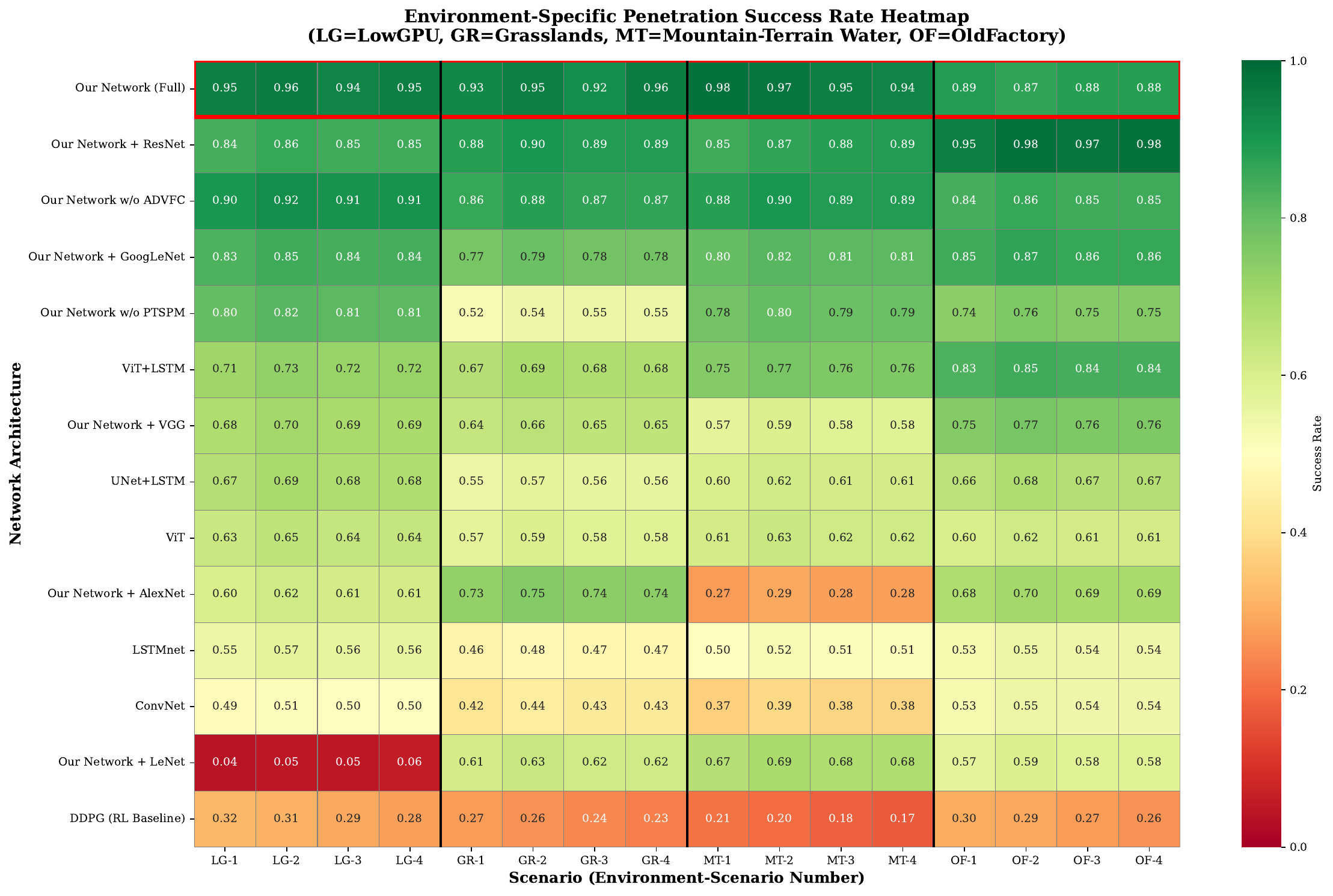}
    \caption{Environment-specific penetration success rate heatmap across all architectures and scenarios. Each cell represents success rate (darker = higher). Our network (top row) maintains consistently high performance across all scenarios, while baseline methods show significant environment-dependent variability.}
    \label{fig:env_specific_heatmap}
\end{figure*}

To understand performance characteristics in different operational contexts, we conducted detailed analysis of success rates across all 16 scenarios (4 scenarios per environment). Figure~\ref{fig:env_specific_heatmap} presents a comprehensive heatmap visualization.

\textbf{Environment Difficulty Insights:}

\qs{The heatmap shows that the four maps impose different perceptual burdens rather than a simple difficulty ranking. LowGPU has little clutter but little texture; Grasslands adds sparse irregular backgrounds; Mountain--Terrain Water introduces the strongest unstructured interference; and OldFactory provides richer but more regular geometry. The proposed network remains consistently strong across all four settings, whereas weaker encoders degrade more sharply once threat-background separation becomes difficult.}

\paragraph{Scenario-Specific Performance Patterns}

\begin{figure*}[htbp]
    \centering
    \includegraphics[width=0.95\linewidth]{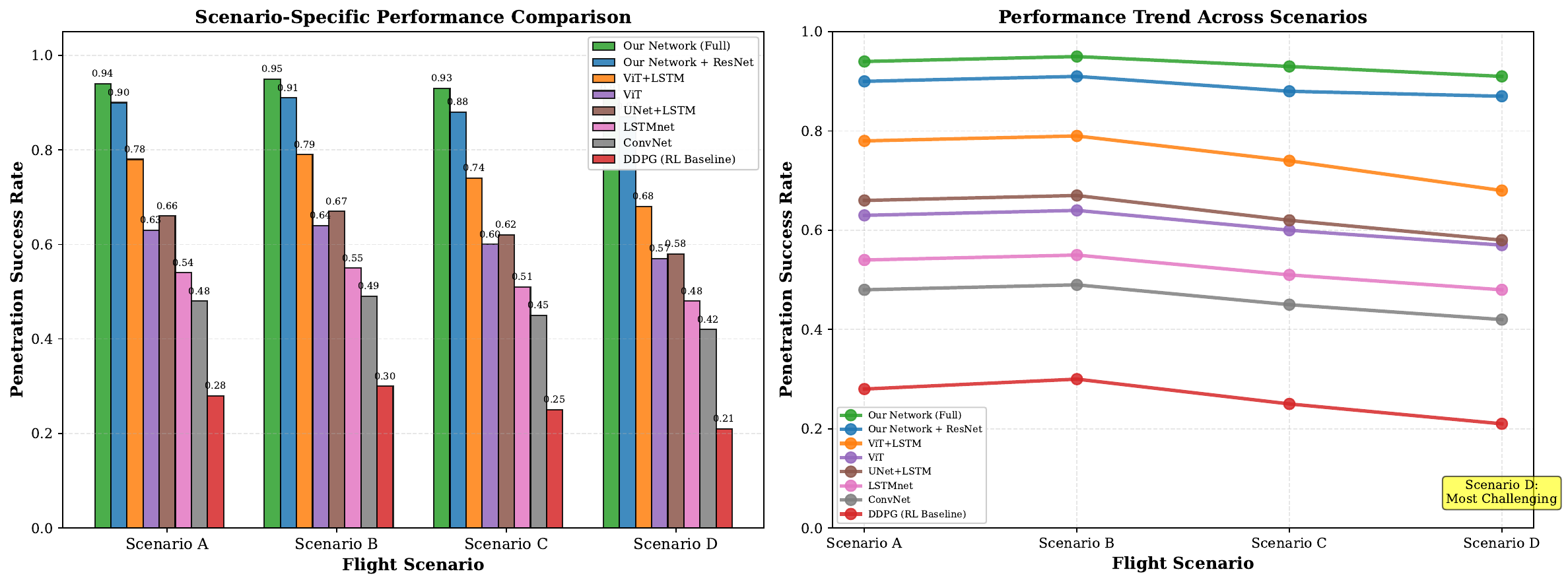}
    \caption{Scenario-specific performance comparison for representative architectures. Our network (blue) maintains consistent high performance across all scenarios, while baseline methods show significant scenario-dependent fluctuations.}
    \label{fig:scenario_comparison}
\end{figure*}

Figure~\ref{fig:scenario_comparison} analyzes performance variations across the four flight scenarios (A, B, C, D) within each environment for selected representative architectures.

\textbf{Scenario Complexity Analysis:}

\qs{The scenario-level results reflect directional asymmetry and effective engagement conditions. Scenario~A tests asymmetric interceptor placement around the nominal path and therefore exposes policies that cannot choose the correct lateral or vertical evasive response. Scenario~B increases arrangement randomness, making fixed response biases more costly. Scenarios~C and D add uncertainty in the UAV initial position, altering early engagement geometry and reducing correction time in some trials. These harder settings more strongly penalize late or inflexible avoidance decisions.}

\qs{Representative failures mainly follow two patterns: repeated escape attempts along a preferred side that becomes blocked, and delayed direction switching after the engagement window has already shrunk. Successful trajectories typically redirect earlier and adapt the avoidance side to the instantaneous threat distribution.}

\paragraph{Sensitivity to Speed and Threat-Count Variations}

\begin{figure*}[htbp]
    \centering
    \includegraphics[width=0.95\linewidth]{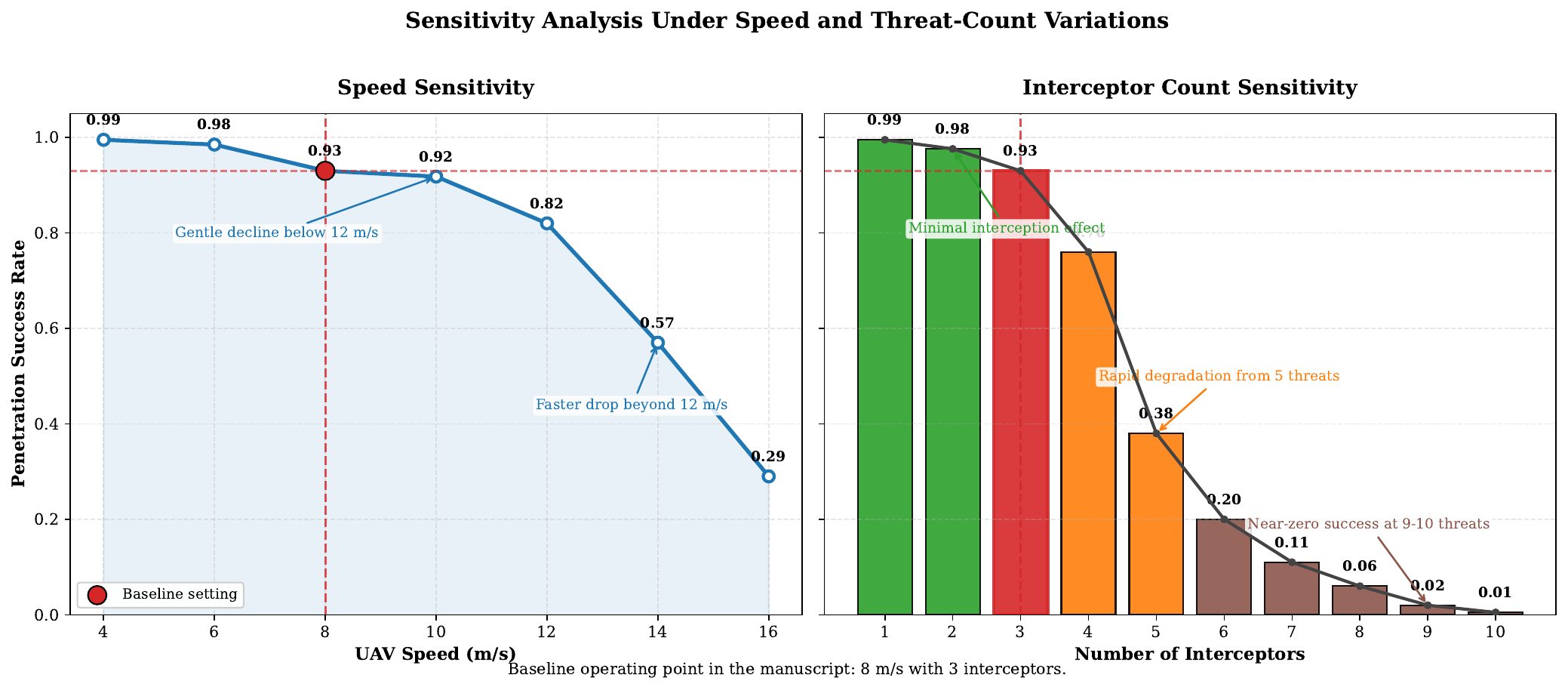}
    \caption{Sensitivity analysis under speed and threat-count variations. Left: penetration success rate as UAV speed varies from 4 to 16~m/s. Right: penetration success rate as the number of interceptors increases from 1 to 10. The nominal operating point used in the main manuscript is highlighted in red (8~m/s, 3 interceptors, success rate 0.93).}
    \label{fig:speed_threat_sensitivity}
\end{figure*}

\qs{To further examine the operational scope of the proposed policy beyond the nominal setting used in the main experiments, we conducted additional sensitivity studies by varying the UAV flight speed and the number of interceptors around the baseline configuration of 8~m/s and three threats. Figure~\ref{fig:speed_threat_sensitivity} summarizes the resulting success-rate trends.}

\qs{The policy remains strong from 4 to 10~m/s (0.995, 0.985, 0.93, and 0.918) and remains usable at 12~m/s (0.82), but drops to 0.57 at 14~m/s and 0.29 at 16~m/s. Thus, the method tolerates moderate speed variation around the nominal regime, while much faster engagements reduce the time available for perception-to-control arbitration and move the dynamics outside the regime emphasized in training.}

\qs{A similar pattern appears for threat count. The policy performs strongly with one to three interceptors (0.995, 0.976, 0.93) and remains partially effective with four (0.76), but degrades rapidly from five onward. This suggests limited scalability beyond the nominal three-interceptor setting, as dense threats sharply reduce feasible escape corridors and stress the single-policy arbitration mechanism.}

\qs{These experiments refine the scope of the paper: the method shows strong cross-scenario and cross-environment robustness, moderate tolerance to speed variation, and limited scalability beyond three threats within the studied homogeneous single-UAV regime. Transfer to heterogeneous UAV platforms with different dynamics or sensing/actuation envelopes remains future work.}





\paragraph{Comparative Advantage Quantification}

To quantify our network's advantages, we computed relative performance improvements over baseline methods across different operational contexts. Table~\ref{tab:relative_improvement} summarizes these metrics.

\begin{table*}[htbp]
    \centering
    \caption{Relative performance improvement of our network over baseline methods}
    \label{tab:relative_improvement}
    \begin{tabular}{l|c|c|c}
        \hline
        \textbf{Comparison} & \textbf{Absolute Gain} & \textbf{Relative Gain} & \textbf{Context} \\
        \hline
        vs. Direct Line Method & +0.76 & +447\% & Naive baseline \\
        vs. Best Baseline (ViT+LSTM) & +0.18 & +24\% & Overall average \\
        vs. ViT+LSTM (Mountain--Water) & +0.20 & +26\% & Hardest environment \\
        vs. ViT (Overall) & +0.32 & +52\% & Transformer baseline \\
        \qs{vs. DDPG (RL Baseline)} & \qs{+0.67} & \qs{+258\%} & \qs{RL baseline} \\
        \qs{vs. DDPG (Mountain--Water)} & \qs{+0.77} & \qs{+405\%} & \qs{RL in hardest env} \\
        vs. ResNet (Our framework) & +0.04 & +4.5\% & VFEM contribution \\
        Full vs. w/o PTSPM & +0.15 & +19\% & PTSPM contribution \\
        Full vs. w/o ADVFC & +0.05 & +5.7\% & ADVFC contribution \\
        \hline
        Approach to Expert (APF) & -0.06 & 93.9\% of expert & Expert benchmark \\
        \hline
    \end{tabular}
\end{table*}

\textbf{Key Performance Takeaways:}

\qs{Overall, the results show that the proposed framework approaches expert-level performance while remaining computationally practical. VFEM extracts threat-relevant depth geometry, PTSPM improves temporal guidance consistency, and ADVFC refines the balance between mission progress and evasive response. The strong performance across environments, scenarios, and the added sensitivity study indicates generalization within the studied homogeneous single-UAV regime.}

\qs{The DDPG comparison further clarifies the training choice: with the same architecture, direct RL reaches only 0.26 success, indicating that this high-dimensional visual-control task remains difficult without specialized rewards and hierarchical training; APF-guided behavior cloning is therefore more reliable under the present setting.}

\FloatBarrier

\section{Conclusions and Future Work}

\subsection{Conclusions}

This paper presented an end-to-end ``perception–decision'' network for UAV penetration based on depth-camera input. \qs{The proposed framework combines a visual feature extraction module, a positional time-series prediction module, and an adaptive control fusion module to map partial sensor observations directly to multi-dimensional flight commands. Within the simulated penetration setting considered here, the results show that this integrated design can effectively couple visual threat perception, trajectory-aware guidance, and evasive control.}

\qs{The experiments indicate strong penetration performance across diverse scenarios and environments, and the ablation study confirms that the visual, temporal, and fusion components play complementary roles. The added sensitivity study shows useful robustness to moderate speed variation and modest expansion beyond three interceptors, with degradation under much faster engagements or dense threats. The DDPG comparison further suggests that, for the present high-dimensional visual policy, APF-guided behavior cloning is more practical and sample efficient than direct RL under the same setting.}

\qs{Several limitations should also be noted. The policy is shaped by APF-derived supervision and should be interpreted as APF-informed avoidance learning under partial observation. The study also focuses on a homogeneous single-UAV simulation centered on 8~m/s and three interceptors, with predefined target geometry and a mid-level control abstraction. The policy outputs translational guidance rather than full 6-DOF actuator commands, so deployment would still require a stabilized low-level flight-control stack. Although the sensitivity study provides evidence of moderate robustness to speed and threat-count variation, we do not claim validated transfer to heterogeneous UAV platforms with substantially different dynamics. Penetration success rate is emphasized because it most directly reflects task completion under the designed scenarios.}

\subsection{Future Work}

\qs{Future work will focus on extending the framework beyond the current simulation assumptions. Important directions include improving perception across wider visual scales, studying wider speed envelopes, denser and more heterogeneous threat scenarios, and validating transfer across UAV platforms with different flight dynamics and sensing/actuation characteristics. It is also important to design training schemes that better combine expert priors with stronger reinforcement-learning optimization. Real-world transfer remains essential, since practical deployment will require validation under realistic sensing noise, flight dynamics, and environment variability.}

\printcredits

\section*{Declaration of competing interest}
The authors declare that they have no known competing financial interests or personal relationships that could have appeared to influence the work reported in this paper.

\section*{Acknowledgments}
This work was supported in part by the National Natural Science Foundationof China under Grant 62306232, and in part by the Natural Science Basic Research Program of Shaanxi Province under Grant 2023-JC-QN-0662.

\section*{Data availability}
Data will be made available on request.


\begin{thebibliography}{37}
	\expandafter\ifx\csname natexlab\endcsname\relax\def\natexlab#1{#1}\fi
	\providecommand{\bibinfo}[2]{#2}
	\ifx\xfnm\relax \def\xfnm[#1]{\unskip,\space#1}\fi
	\bibitem[{Kaifang et~al.(2021)Kaifang, Bo, Xiaoguang, Zijian, and
		Zhipeng}]{kaifang_learning-based_2021}
	\bibinfo{author}{W.~Kaifang}, \bibinfo{author}{L.~Bo},
	\bibinfo{author}{G.~Xiaoguang}, \bibinfo{author}{H.~Zijian},
	\bibinfo{author}{Y.~Zhipeng},
	\newblock \bibinfo{title}{A learning-based flexible autonomous motion control
		method for {UAV} in dynamic unknown environments},
	\newblock \bibinfo{journal}{Journal of Systems Engineering and Electronics}
	\bibinfo{volume}{32} (\bibinfo{year}{2021}) \bibinfo{pages}{1490--1508}.
	\bibitem[{Fagundes-Junior et~al.(2024)Fagundes-Junior, de~Carvalho, Ferreira,
		and Brandão}]{Fagundes-Junior._2024}
	\bibinfo{author}{L.~A. Fagundes-Junior}, \bibinfo{author}{K.~B. de~Carvalho},
	\bibinfo{author}{R.~S. Ferreira}, \bibinfo{author}{A.~S. Brandão},
	\newblock \bibinfo{title}{Machine learning for unmanned aerial vehicles
		navigation: An overview},
	\newblock \bibinfo{journal}{SN Computer Science} \bibinfo{volume}{5}
	(\bibinfo{year}{2024}).
	\bibitem[{Zhuang et~al.(2024)Zhuang, Li, Wang, Liu, and
		Li}]{zhuang_optimization_2024}
	\bibinfo{author}{X.~Zhuang}, \bibinfo{author}{D.~Li},
	\bibinfo{author}{Y.~Wang}, \bibinfo{author}{X.~Liu}, \bibinfo{author}{H.~Li},
	\newblock \bibinfo{title}{Optimization of high-speed fixed-wing {UAV}
		penetration strategy based on deep reinforcement learning},
	\newblock \bibinfo{journal}{Aerospace Science and Technology}
	\bibinfo{volume}{148} (\bibinfo{year}{2024}) \bibinfo{pages}{109089}.
	\bibitem[{Zeng and Tang(2022)}]{zeng_mec-assisted_2022}
	\bibinfo{author}{Y.~Zeng}, \bibinfo{author}{J.~Tang},
	\newblock \bibinfo{title}{{MEC}-assisted real-time data acquisition and
		processing for {UAV} with general missions},
	\newblock \bibinfo{journal}{IEEE Transactions on Vehicular Technology}
	\bibinfo{volume}{72} (\bibinfo{year}{2022}) \bibinfo{pages}{1058--1072}.
	\bibitem[{Li et~al.(2024)Li, Wang, Song, Yang, Wan, and
		Zhang}]{li_multi-uav_2024}
	\bibinfo{author}{B.~Li}, \bibinfo{author}{J.~Wang}, \bibinfo{author}{C.~Song},
	\bibinfo{author}{Z.~Yang}, \bibinfo{author}{K.~Wan},
	\bibinfo{author}{Q.~Zhang},
	\newblock \bibinfo{title}{Multi-{UAV} roundup strategy method based on deep
		reinforcement learning {CEL}-{MADDPG} algorithm},
	\newblock \bibinfo{journal}{Expert Systems with Applications}
	\bibinfo{volume}{245} (\bibinfo{year}{2024}) \bibinfo{pages}{123018--123018}.
	\bibitem[{Zeng et~al.(2024)Zeng, Gao, Xu, Zhang, Li, and
		Wang}]{zeng_detection_2024}
	\bibinfo{author}{B.~Zeng}, \bibinfo{author}{S.~Gao}, \bibinfo{author}{Y.~Xu},
	\bibinfo{author}{Z.~Zhang}, \bibinfo{author}{F.~Li},
	\bibinfo{author}{C.~Wang},
	\newblock \bibinfo{title}{Detection of military targets on ground and sea by
		{UAVs} with low-altitude oblique perspective},
	\newblock \bibinfo{journal}{Remote Sensing} \bibinfo{volume}{16}
	(\bibinfo{year}{2024}) \bibinfo{pages}{1288}.
	\bibitem[{Moreira et~al.(2021)Moreira, Xu, Meng, Gupta, He, Tiwari, Guo, and
		Tao}]{moreira_cluster_2021}
	\bibinfo{author}{C.~Moreira}, \bibinfo{author}{J.~Xu},
	\bibinfo{author}{Y.~Meng}, \bibinfo{author}{D.~Gupta},
	\bibinfo{author}{J.~He}, \bibinfo{author}{P.~Tiwari},
	\bibinfo{author}{C.~Guo}, \bibinfo{author}{S.~Tao},
	\newblock \bibinfo{title}{A cluster {UAV} inspired honeycomb defense system to
		confront military {IoT}: a dynamic game approach},
	\newblock in: \bibinfo{booktitle}{soft computing}, \bibinfo{publisher}{Springer
		Science and Business Media LLC}, \bibinfo{year}{2021}, pp.
	\bibinfo{pages}{1--11}.
	\bibitem[{Luo et~al.(2022)Luo, Song, Zhao, and Liu}]{luo_uav-cooperative_2022}
	\bibinfo{author}{Y.~Luo}, \bibinfo{author}{J.~Song}, \bibinfo{author}{K.~Zhao},
	\bibinfo{author}{Y.~Liu},
	\newblock \bibinfo{title}{{UAV}-cooperative penetration dynamic-tracking
		interceptor method based on {DDPG}},
	\newblock \bibinfo{journal}{Applied Sciences} \bibinfo{volume}{12}
	(\bibinfo{year}{2022}) \bibinfo{pages}{1618}.
	\bibitem[{Tang et~al.(2024)Tang, Li, and Sun}]{tang_review_2024}
	\bibinfo{author}{P.~Tang}, \bibinfo{author}{J.~Li}, \bibinfo{author}{H.~Sun},
	\newblock \bibinfo{title}{A review of electric {UAV} visual detection and
		navigation technologies for emergency rescue missions},
	\newblock \bibinfo{journal}{Sustainability} \bibinfo{volume}{16}
	(\bibinfo{year}{2024}) \bibinfo{pages}{2105}.
	\bibitem[{Wang et~al.(2025)Wang, Luo, Zheng, Sun, Zheng, Liu, and
		Jin}]{wang_detection_2025}
	\bibinfo{author}{S.~Wang}, \bibinfo{author}{Y.~Luo},
	\bibinfo{author}{Y.~Zheng}, \bibinfo{author}{Z.~Sun},
	\bibinfo{author}{Y.~Zheng}, \bibinfo{author}{T.~Liu},
	\bibinfo{author}{Z.~Jin},
	\newblock \bibinfo{title}{Detection and recognition of {UAV} radio frequency
		signals based on time--frequency processing and transfer learning with
		multi-channel input},
	\newblock \bibinfo{journal}{Signal, Image and Video Processing}
	\bibinfo{volume}{19} (\bibinfo{year}{2025}) \bibinfo{pages}{868}.
	\bibitem[{Matsuda et~al.(2020)Matsuda, Kaneko, Hiraguri, Nishimori, Kimura, and
		Nakao}]{matsuda_adaptive_2020}
	\bibinfo{author}{T.~Matsuda}, \bibinfo{author}{M.~Kaneko},
	\bibinfo{author}{T.~Hiraguri}, \bibinfo{author}{K.~Nishimori},
	\bibinfo{author}{T.~Kimura}, \bibinfo{author}{A.~Nakao},
	\newblock \bibinfo{title}{Adaptive {Direction} {Control} for {UAV}
		{Full}-{Duplex} {Relay} {Networks} {Using} {Multiple} {Directional}
		{Antennas}},
	\newblock \bibinfo{journal}{IEEE Access} \bibinfo{volume}{8}
	(\bibinfo{year}{2020}) \bibinfo{pages}{85083--85093}.
	\bibitem[{Zhang et~al.(2023)Zhang, Xuan, Zhang, Yao, Li, and
		Li}]{zhang_path_2023}
	\bibinfo{author}{D.~Zhang}, \bibinfo{author}{Z.~Xuan},
	\bibinfo{author}{Y.~Zhang}, \bibinfo{author}{J.~Yao},
	\bibinfo{author}{X.~Li}, \bibinfo{author}{X.~Li},
	\newblock \bibinfo{title}{Path planning of unmanned aerial vehicle in complex
		environments based on state-detection twin delayed deep deterministic policy
		gradient},
	\newblock \bibinfo{journal}{Machines} \bibinfo{volume}{11}
	(\bibinfo{year}{2023}) \bibinfo{pages}{108}.
	\bibitem[{Li et~al.(2023)Li, Xiong, and She}]{li_uav_2023}
	\bibinfo{author}{J.~Li}, \bibinfo{author}{Y.~Xiong}, \bibinfo{author}{J.~She},
	\newblock \bibinfo{title}{{UAV} path planning for target coverage task in
		dynamic environment},
	\newblock \bibinfo{journal}{IEEE Internet of Things Journal}
	(\bibinfo{year}{2023}).
	\bibitem[{Alahmed et~al.(2024)Alahmed, Abadla, and
		Ansari}]{alahmed_enhancing_2024}
	\bibinfo{author}{Y.~Alahmed}, \bibinfo{author}{R.~Abadla},
	\bibinfo{author}{M.~J.~A. Ansari},
	\newblock \bibinfo{title}{Enhancing {Safety} in {Autonomous} {Vehicles} through
		{Advanced} {AI}-{Driven} {Perception} and {Decision}-{Making} {Systems}},
	\newblock in: \bibinfo{booktitle}{2024 {Fifth} {International} {Conference} on
		{Intelligent} {Data} {Science} {Technologies} and {Applications} ({IDSTA})},
	\bibinfo{publisher}{IEEE}, \bibinfo{year}{2024}, pp.
	\bibinfo{pages}{208--217}.
	\bibitem[{Koubaa et~al.(2021)Koubaa, Azar, Ammar, Hameed, Casalino, Benjdira,
		Kazim, Khamis, Mohamed, Ibrahim, and Ibrahim}]{koubaa_drone_2021}
	\bibinfo{author}{A.~Koubaa}, \bibinfo{author}{A.~T. Azar},
	\bibinfo{author}{A.~Ammar}, \bibinfo{author}{I.~A. Hameed},
	\bibinfo{author}{G.~Casalino}, \bibinfo{author}{B.~Benjdira},
	\bibinfo{author}{M.~Kazim}, \bibinfo{author}{A.~M. Khamis},
	\bibinfo{author}{N.~A. Mohamed}, \bibinfo{author}{H.~A. Ibrahim},
	\bibinfo{author}{Z.~F. Ibrahim},
	\newblock \bibinfo{title}{Drone {Deep} {Reinforcement} {Learning}: {A}
		{Review}},
	\newblock \bibinfo{journal}{Electronics} \bibinfo{volume}{10}
	(\bibinfo{year}{2021}) \bibinfo{pages}{999}.
	\bibitem[{Liu et~al.(2023)Liu, Zhang, and Su}]{liu_ppo-based_2023}
	\bibinfo{author}{Z.~Liu}, \bibinfo{author}{Q.~Zhang}, \bibinfo{author}{Y.~Su},
	\newblock \bibinfo{title}{{PPO}-{Based} {Joint} {Optimization} for
		{UAV}-{Assisted} {Edge} {Computing} {Networks}},
	\newblock \bibinfo{journal}{Applied Sciences} \bibinfo{volume}{13}
	(\bibinfo{year}{2023}) \bibinfo{pages}{12828}.
	\bibitem[{Cui et~al.(2023)Cui, Guan, Luo, and Zhang}]{cui_intelligent_2023}
	\bibinfo{author}{Z.~Cui}, \bibinfo{author}{W.~Guan}, \bibinfo{author}{W.~Luo},
	\bibinfo{author}{X.~Zhang},
	\newblock \bibinfo{title}{Intelligent navigation method for multiple marine
		autonomous surface ships based on improved {PPO} algorithm},
	\newblock \bibinfo{journal}{Ocean engineering} \bibinfo{volume}{287}
	(\bibinfo{year}{2023}) \bibinfo{pages}{115783}.
	\bibitem[{Wang et~al.(2019)Wang, Wang, Shen, and Zhang}]{wang_autonomous_2019}
	\bibinfo{author}{C.~Wang}, \bibinfo{author}{J.~Wang},
	\bibinfo{author}{Y.~Shen}, \bibinfo{author}{X.~Zhang},
	\newblock \bibinfo{title}{Autonomous {Navigation} of {UAVs} in {Large}-{Scale}
		{Complex} {Environments}: {A} {Deep} {Reinforcement} {Learning} {Approach}},
	\newblock \bibinfo{journal}{IEEE Transactions on Vehicular Technology}
	\bibinfo{volume}{68} (\bibinfo{year}{2019}) \bibinfo{pages}{2124--2136}.
	\bibitem[{Ding et~al.(2022)Ding, Gao, Liu, Piao, Pan, Du, Yang, and
		Yin}]{ding_monocular_2022}
	\bibinfo{author}{J.~Ding}, \bibinfo{author}{L.~Gao}, \bibinfo{author}{W.~Liu},
	\bibinfo{author}{H.~Piao}, \bibinfo{author}{J.~Pan}, \bibinfo{author}{Z.~Du},
	\bibinfo{author}{X.~Yang}, \bibinfo{author}{B.~Yin},
	\newblock \bibinfo{title}{Monocular camera-based complex obstacle avoidance via
		efficient deep reinforcement learning},
	\newblock \bibinfo{journal}{IEEE Transactions on Circuits and Systems for Video
		Technology} \bibinfo{volume}{33} (\bibinfo{year}{2022})
	\bibinfo{pages}{756--770}.
	\bibitem[{Luo et~al.(2023)Luo, Liang, and Li}]{luo_uav_2023}
	\bibinfo{author}{J.~Luo}, \bibinfo{author}{Q.~Liang}, \bibinfo{author}{H.~Li},
	\newblock \bibinfo{title}{{UAV} penetration mission path planning based on
		improved holonic particle swarm optimization},
	\newblock \bibinfo{journal}{Journal of Systems Engineering and Electronics}
	\bibinfo{volume}{34} (\bibinfo{year}{2023}) \bibinfo{pages}{197--213}.
	\bibitem[{Zhang et~al.(2020)Zhang, Wu, Dai, and He}]{zhang_novel_2020}
	\bibinfo{author}{Z.~Zhang}, \bibinfo{author}{J.~Wu}, \bibinfo{author}{J.~Dai},
	\bibinfo{author}{C.~He},
	\newblock \bibinfo{title}{A {Novel} {Real}-{Time} {Penetration} {Path}
		{Planning} {Algorithm} for {Stealth} {UAV} in {3D} {Complex} {Dynamic}
		{Environment}},
	\newblock \bibinfo{journal}{IEEE Access} \bibinfo{volume}{8}
	(\bibinfo{year}{2020}) \bibinfo{pages}{122757--122771}.
	\bibitem[{Chen et~al.(2022)Chen, Ling, Zhang, You, Liu, and
		Du}]{chen_coverage_2022}
	\bibinfo{author}{J.~Chen}, \bibinfo{author}{F.~Ling},
	\bibinfo{author}{Y.~Zhang}, \bibinfo{author}{T.~You},
	\bibinfo{author}{Y.~Liu}, \bibinfo{author}{X.~Du},
	\newblock \bibinfo{title}{Coverage path planning of heterogeneous unmanned
		aerial vehicles based on ant colony system},
	\newblock \bibinfo{journal}{Swarm and Evolutionary Computation}
	\bibinfo{volume}{69} (\bibinfo{year}{2022}) \bibinfo{pages}{101005}.
	\bibitem[{Chen et~al.(2021)Chen, Zhang, Wu, You, and Ning}]{chen_adaptive_2021}
	\bibinfo{author}{J.~Chen}, \bibinfo{author}{Y.~Zhang}, \bibinfo{author}{L.~Wu},
	\bibinfo{author}{T.~You}, \bibinfo{author}{X.~Ning},
	\newblock \bibinfo{title}{An adaptive clustering-based algorithm for automatic
		path planning of heterogeneous {UAVs}},
	\newblock \bibinfo{journal}{IEEE Transactions on Intelligent Transportation
		Systems} \bibinfo{volume}{23} (\bibinfo{year}{2021})
	\bibinfo{pages}{16842--16853}.
	\bibitem[{Ahmad et~al.(2024)Ahmad, Zahwe, Nasser, and
		Clement}]{ahmad_path_2024}
	\bibinfo{author}{A.~H. Ahmad}, \bibinfo{author}{O.~Zahwe},
	\bibinfo{author}{A.~Nasser}, \bibinfo{author}{B.~Clement},
	\newblock \bibinfo{title}{Path planning for unmanned aerial vehicles in dynamic
		environments: {A} novel approach using improved {A}* and {Grey} {Wolf}
		{Optimizer}},
	\newblock \bibinfo{journal}{World Electric Vehicle Journal}
	\bibinfo{volume}{15} (\bibinfo{year}{2024}) \bibinfo{pages}{531}.
	\bibitem[{Wu et~al.(2024)Wu, Zhang, Jing, and Gao}]{wu_dynamic_2024}
	\bibinfo{author}{T.~Wu}, \bibinfo{author}{Z.~Zhang}, \bibinfo{author}{F.~Jing},
	\bibinfo{author}{M.~Gao},
	\newblock \bibinfo{title}{A dynamic path planning method for uavs based on
		improved informed-rrt* fused dynamic windows},
	\newblock \bibinfo{journal}{Drones} \bibinfo{volume}{8} (\bibinfo{year}{2024})
	\bibinfo{pages}{539}.
	\bibitem[{Kahouadji et~al.(2020)Kahouadji, Mokhtari, Choukchou-Braham, and
		Cherki}]{kahouadji_real-time_2020}
	\bibinfo{author}{M.~Kahouadji}, \bibinfo{author}{M.~R. Mokhtari},
	\bibinfo{author}{A.~Choukchou-Braham}, \bibinfo{author}{B.~Cherki},
	\newblock \bibinfo{title}{Real-time attitude control of 3 {DOF} quadrotor {UAV}
		using modified {Super} {Twisting} algorithm},
	\newblock \bibinfo{journal}{Journal of The Franklin Institute-engineering and
		Applied Mathematics} \bibinfo{volume}{357} (\bibinfo{year}{2020})
	\bibinfo{pages}{2681--2695}.
	\bibitem[{Chen et~al.(2016)Chen, Shi, and Lim}]{chen_adaptive_2016}
	\bibinfo{author}{M.~Chen}, \bibinfo{author}{P.~Shi}, \bibinfo{author}{C.-C.
		Lim},
	\newblock \bibinfo{title}{Adaptive {Neural} {Fault}-{Tolerant} {Control} of a
		3-{DOF} {Model} {Helicopter} {System}},
	\newblock in: \bibinfo{booktitle}{systems man and cybernetics},
	volume~\bibinfo{volume}{46}, \bibinfo{publisher}{IEEE}, \bibinfo{year}{2016},
	pp. \bibinfo{pages}{260--270}.
	\bibitem[{Zhang et~al.(2021)Zhang, Sun, Liu, Lv, and
		Deng}]{zhang_event-triggered_2021}
	\bibinfo{author}{B.~Zhang}, \bibinfo{author}{X.~Sun}, \bibinfo{author}{S.~Liu},
	\bibinfo{author}{M.~Lv}, \bibinfo{author}{X.~Deng},
	\newblock \bibinfo{title}{Event-triggered adaptive fault-tolerant
		synchronization tracking control for multiple 6-{DOF} fixed-wing {UAVs}},
	\newblock \bibinfo{journal}{IEEE Transactions on Vehicular Technology}
	\bibinfo{volume}{71} (\bibinfo{year}{2021}) \bibinfo{pages}{148--161}.
	\bibitem[{Fu et~al.(2022)Fu, Sun, Yao, and Wu}]{fu_trajectory_2022}
	\bibinfo{author}{J.~Fu}, \bibinfo{author}{G.~Sun}, \bibinfo{author}{W.~Yao},
	\bibinfo{author}{L.~Wu},
	\newblock \bibinfo{title}{On trajectory homotopy to explore and penetrate
		dynamically of multi-{UAV}},
	\newblock \bibinfo{journal}{IEEE Transactions on Intelligent Transportation
		Systems} \bibinfo{volume}{23} (\bibinfo{year}{2022})
	\bibinfo{pages}{24008--24019}.
	\bibitem[{Yang et~al.(2024)Yang, Yuan, Wang, Huang, and
		Zhou}]{yang_autonomous_2024}
	\bibinfo{author}{Z.~Yang}, \bibinfo{author}{Z.~Yuan},
	\bibinfo{author}{X.~Wang}, \bibinfo{author}{J.~Huang},
	\bibinfo{author}{D.~Zhou},
	\newblock \bibinfo{title}{Autonomous control of {UAV} trajectory based on
		{RHC}-{Radau} method in complex penetration combat environment},
	\newblock \bibinfo{journal}{Aerospace Science and Technology}
	\bibinfo{volume}{146} (\bibinfo{year}{2024}) \bibinfo{pages}{108915--108915}.
	\bibitem[{Ali et~al.(2024)Ali, Shi, and Zhu}]{ali_path_2024}
	\bibinfo{author}{A.~A. Ali}, \bibinfo{author}{J.-F. Shi},
	\bibinfo{author}{Z.~H. Zhu},
	\newblock \bibinfo{title}{Path planning of 6-{DOF} free-floating space robotic
		manipulators using reinforcement learning},
	\newblock \bibinfo{journal}{Acta Astronautica} \bibinfo{volume}{224}
	(\bibinfo{year}{2024}) \bibinfo{pages}{367--378}.
	\bibitem[{Cui and Wang(2021)}]{cui_uav_2021}
	\bibinfo{author}{Z.~Cui}, \bibinfo{author}{Y.~Wang},
	\newblock \bibinfo{title}{{UAV} {Path} {Planning} {Based} on {Multi}-{Layer}
		{Reinforcement} {Learning} {Technique}},
	\newblock \bibinfo{journal}{IEEE Access} \bibinfo{volume}{9}
	(\bibinfo{year}{2021}) \bibinfo{pages}{59486--59497}.
	\bibitem[{Li et~al.(2024)Li, Yang, Gao, Du, Serikawa, and
		Zhang}]{li_6dof-3d:_2024}
	\bibinfo{author}{Z.~Li}, \bibinfo{author}{Z.~Yang}, \bibinfo{author}{Y.~Gao},
	\bibinfo{author}{Y.~Du}, \bibinfo{author}{S.~Serikawa},
	\bibinfo{author}{L.~Zhang},
	\newblock \bibinfo{title}{{6DoF}-{3D}: {Efficient} and accurate {3D} object
		detection using six degrees-of-freedom for autonomous driving},
	\newblock \bibinfo{journal}{Expert Systems with Applications}
	\bibinfo{volume}{238} (\bibinfo{year}{2024}) \bibinfo{pages}{122319}.
	\bibitem[{Bhagat and Sujit(2020)}]{bhagat_uav_2020}
	\bibinfo{author}{S.~Bhagat}, \bibinfo{author}{P.~Sujit},
	\newblock \bibinfo{title}{{UAV} {Target} {Tracking} in {Urban} {Environments}
		{Using} {Deep} {Reinforcement} {Learning}},
	\newblock in: \bibinfo{booktitle}{international conference on unmanned aircraft
		systems}, \bibinfo{publisher}{IEEE}, \bibinfo{year}{2020}.
	\bibitem[{Coates et~al.(2019)Coates, Wenz, Gryte, and
		Johansen}]{coates_propulsion_2019}
	\bibinfo{author}{E.~M. Coates}, \bibinfo{author}{A.~Wenz},
	\bibinfo{author}{K.~Gryte}, \bibinfo{author}{T.~A. Johansen},
	\newblock \bibinfo{title}{Propulsion {System} {Modeling} for {Small}
		{Fixed}-{Wing} {UAVs}},
	\newblock in: \bibinfo{booktitle}{international conference on unmanned aircraft
		systems}, \bibinfo{publisher}{Institute of Electrical and Electronics
		Engineers (IEEE)}, \bibinfo{year}{2019}.
	\bibitem[{Marzouk(2024)}]{marzouk_coupled_2024}
	\bibinfo{author}{O.~A. Marzouk},
	\newblock \bibinfo{title}{Coupled differential-algebraic equations framework
		for modeling six-degree-of-freedom flight dynamics of asymmetric fixed-wing
		aircraft},
	\newblock \bibinfo{journal}{arXiv preprint arXiv:2412.17280}
	(\bibinfo{year}{2024}).
	\bibitem[{Bhattacharya et~al.(2024)Bhattacharya, Rao, Parikh, Kunapuli, Wu,
		Tao, Matni, and Kumar}]{bhattacharya_vision_2024}
	\bibinfo{author}{A.~Bhattacharya}, \bibinfo{author}{N.~Rao},
	\bibinfo{author}{D.~Parikh}, \bibinfo{author}{P.~Kunapuli},
	\bibinfo{author}{Y.~Wu}, \bibinfo{author}{Y.~Tao},
	\bibinfo{author}{N.~Matni}, \bibinfo{author}{V.~Kumar},
	\newblock \bibinfo{title}{Vision {Transformers} for {End}-to-{End}
		{Vision}-{Based} {Quadrotor} {Obstacle} {Avoidance}},
	\newblock \bibinfo{journal}{arXiv preprint arXiv:2405.10391}
	(\bibinfo{year}{2024}).
	
\end{thebibliography}


\end{document}